\ifdefined\AAreferee
  \documentclass[referee]{aa}
\else
  \documentclass{aa}
\fi
\usepackage{graphicx}
\usepackage{txfonts}
\usepackage{longtable}
\usepackage{placeins}
\usepackage{hyperref}
\hypersetup{colorlinks=true,linkcolor=black,citecolor=black,urlcolor=black}
\usepackage{subcaption}

\graphicspath{{./}{figures/}}

\begin{document}

\title{The Evolution of Magnetic Fields in Low-Mass  Young Stars: \\ from  $<1$~Myr to $\sim$130 Myr}

\author{C. Flores\inst{1,2,3,4}\corrauth{christian.flores.g@usach.cl}
  \and M. S. Connelley\inst{5}
  \and B. Reipurth\inst{5}
  \and E. Lee\inst{5}
  \and A. Zurlo\inst{1,3}}

\institute{Instituto de Estudios Astrofísicos, Facultad de Ingeniería y Ciencias,
Universidad Diego Portales, Av. Ejército 441, Santiago, Chile
\and Departamento de Física, Universidad de Santiago de Chile,
Av. Victor Jara 3659, Santiago, Chile
\and Millennium Nucleus on Young Exoplanets and their Moons (YEMS),
Santiago, Chile
\and Center for Interdisciplinary Research in Astrophysics and Space Science (CIRAS), Universidad de Santiago de Chile
\and Institute for Astronomy, University of Hawaii at Manoa,
640 N. Aohoku Place, Hilo, HI 96720, USA}

\date{Received July 31, 2026; accepted December 1, 2026}

\abstract{
Low-mass young stars host strong kilogauss-level magnetic fields through much of their pre-main-sequence evolution, but how these fields evolve as stellar internal structures change remains unclear. We present high-resolution $K$-band iSHELL observations of 37 young stars, primarily members of the TW~Hydrae association, the $\beta$~Pictoris moving group, the Pleiades, and the AB~Doradus moving group. Combining these measurements with previously analyzed Class~I/flat-spectrum and Class~II sources yields a sample of 109 stars spanning ages from $<1$ to $\sim130$~Myr. We derive mean unsigned surface magnetic-field strengths and stellar parameters, and use magnetic stellar-evolution models to infer masses and convective-envelope properties. Kilogauss-level fields persist across a broad range of masses and ages, including after radiative-core formation. Weak fields are instead concentrated among stars with thin convective envelopes, particularly those with convective mass fractions $M_{\rm conv}/M_\star < 0.1$ and radial depths $R_{\rm conv}/R_\star \lesssim 0.35$. Neither mass nor rotation period alone cleanly separates the weak- and strong-field populations. Although Rossby numbers also separate these populations, this appears primarily associated with differences in convective turnover time rather than rotation period. Together with previous studies showing changes in large-scale magnetic fields following radiative-core formation, our results suggest a two-stage evolution starting with an early reorganization of magnetic topology followed by a decline in total unsigned surface field as the convective envelope thins.}


\authorrunning{Flores et al.}
\titlerunning{Evolution of magnetic fields in young stars}
\maketitle
\nolinenumbers

\section{Introduction} \label{sec:intro}

Magnetic fields are a fundamental property of low-mass stars and one of the clearest observable signatures of the dynamo operating in their convective interiors. In young stars, magnetic fields can reach kG strengths and affect surface activity, spottedness, radius inflation, and effective temperature estimates \citep[e.g.,][]{Feiden2016,Somers2020,Kochukhov2021}. The connection between magnetism and stellar structure is therefore twofold: the internal structure of the star controls the dynamo that generates the field, while magnetic fields can also modify the observable properties of the stellar surface. Pre-main sequence stars are particularly useful for studying this connection because their internal structures change rapidly during the first $\sim$100 Myr of evolution.

The structural evolution of young low-mass stars is strongly mass dependent. Stars more massive than $\sim$1~$M_\odot$ develop radiative interiors within the first few Myr, while lower-mass stars remain fully convective for longer and develop radiative interiors at later ages. These changes are expected to affect the dynamo mechanism and, in particular, the magnetic-field topology \citep[e.g.,][]{Gregory2012,Emeriau-Viard2017}. Spectropolarimetric observations have revealed that fully convective T Tauri stars tend to host stronger, simpler, and more axisymmetric poloidal fields, while stars with radiative cores often show weaker large-scale dipoles and more complex multipolar or toroidal geometries \citep[e.g.,][]{Donati2011,Folsom2016,Folsom2018,Villebrun2019}. For intermediate-mass T Tauri stars, \citet{Villebrun2019} found that the incidence of detected magnetic fields drops sharply once the convective envelope becomes very shallow, suggesting that the amount of remaining convection may be more important than the mere presence of a radiative core.

However, it is not yet clear whether this structural evolution produces an equally strong change in the total unsigned surface magnetic field strength. Spectropolarimetric measurements trace the large-scale organized component of the magnetic field and are sensitive to flux cancellation between opposite polarities. By contrast, magnetic field strengths measured from Zeeman broadening in unpolarized spectra trace the disk-integrated unsigned surface field, $\langle B \rangle$, including both large- and small-scale magnetic structures \citep[e.g.,][]{Donati2009,Lavail2019,Kochukhov2021}. Thus, a young star may undergo a substantial reorganization of its large-scale magnetic topology while retaining a strong total surface magnetic field.

Measurements of Zeeman broadening have shown that classical and weak-lined T Tauri stars commonly host kG-level mean surface magnetic fields \citep[e.g.,][]{Johns-Krull2007,Yang2011,Lavail2019,Sokal2020,Lopez-Valdivia2021,Lopez-Valdivia2023,Flores2019,Flores2022}. These studies have established that strong unsigned magnetic fields are common during the first few Myr of stellar evolution. More recently, \citet{Wanderley2024} measured kG-level magnetic fields in M-dwarf members of the Pleiades, showing that strong unsigned fields can also persist to ages of $\sim$100 Myr in low-mass stars. Together, these results suggest that the disappearance or weakening of the total surface field may not occur simply when a star develops a radiative core.

The key question is therefore whether the mean unsigned magnetic field strength of young stars is primarily controlled by age, mass, rotation, the emergence of a radiative core, or the thinning of the convective envelope. If the transition from fully convective to partially radiative interiors directly suppresses the dynamo responsible for the surface field, then $\langle B \rangle$ should weaken as stars cross that boundary. Alternatively, the large-scale topology may change at the fully convective boundary while the total unsigned surface field remains strong until the convective envelope becomes too shallow to sustain a kG-level dynamo.

In this work, we address this question using high-resolution $K$-band iSHELL observations of 37 young stars, mainly in the TW~Hydrae association, the $\beta$~Pictoris moving group, the Pleiades, and the AB~Doradus moving group. These populations span ages of $\sim$10--130 Myr, covering the post-disk stage during which low-mass stars evolve from mostly convective interiors toward their early main-sequence structures. 
We combine these measurements with Class~I/flat-spectrum and Class~II sources previously observed with iSHELL and analyzed in a similar way \citep{Flores2019,Flores2022,Flores2024,Connelley2026ApJ}, allowing us to study the evolution of $\langle B \rangle$ from $<1$ Myr to $\sim$130 Myr.

The paper is organized as follows. In Section~\ref{sec:observations}, we describe our sample, observations, and data reduction. In Section~\ref{sec:modeling}, we present the spectral modeling used to derive stellar parameters and magnetic field strengths. In Section~\ref{sec:results}, we present the measured stellar parameters and investigate the evolution of the mean magnetic field strength across our sample. In Section~\ref{sec:discussion}, we examine which stellar properties are most closely associated with the sharp decline in magnetic field strength observed in a small subset of sources. Our conclusions are summarized in Section~\ref{sec:summary}.

\section{Observations and Data Reduction} \label{sec:observations}

\subsection{Sample selection}
We selected young sources (mainly Class III sources) primarily from four intermediate-age stellar populations: TW~Hya, with an age of $7$--$13$~Myr \citep{Barrado2006}; $\beta$~Pic, with an age of $20$--$25$~Myr \citep{Mamajek2014}; the Pleiades, with an age of $100$--$125$~Myr \citep{Stauffer1998,Bouvier2018,Barrado2004,Gossage2018}; and AB~Doradus, with an age of $\sim130$~Myr \citep{Luhman2005}. The Class~III sample spans spectral types M4--F7 and model masses of approximately $0.43$--$1.29\,M_\odot$. All targets are bright in the $K$ band, with magnitudes $K<10$, and are observable from Maunakea, with declinations $\delta>-35^\circ$. These populations complement our previous work on Class~I/flat-spectrum and Class~II sources with model ages from $<0.1$ to $\sim18$~Myr \citep{Flores2024,Flores2022}.

Most of the stars presented in this work (33 of the 37) have membership probabilities determined with the BANYAN~$\Sigma$ program \citep{Gagne2018}. Three sources: HIP~12545, TYC~915-1391-1, and 2MASS~J16430128-1754 were thought to be part of the groups above, yet the BANYAN~$\Sigma$ program does not assign high probability to being members of the groups. One additional source, TYC~112-1486-1, belongs to the 32~Ori association and is grouped with the similarly aged $\beta$~Pic stars. We have kept all four sources in our analysis given, as their derived parameters still inform us about the evolution of magnetic fields, and thus are within the main goal of the paper.

\subsection{Observations}
We observed the 37 Class~III sources between 2018 June 28, and 2021 February 19, using the high-resolution near-infrared echelle spectrograph iSHELL on IRTF \citep{Rayner2016}. These targets are presented in Table \ref{table:observing_table} of the Apendix.  The observations were performed in the $K2$ mode, thus from 2.09 to 2.38 $\mu$m, using the 0\farcs75 slit to achieve a spectral resolution of $R\sim50,000$.  Due to a known fringing issue in the iSHELL spectra, we decided to adopt the following observing strategy. First, we guided on a young star and integrated on it long enough to obtain a spectrum with a signal-to-noise ratio (S/N) $>50$ (per pixel). We immediately acquired a set of calibration spectra consisting of $K$-band flats and arc-lamp spectra. Then, we observed a nearby telluric A0 standard star typically within 0.1 airmasses of the young source and integrated on it long enough to achieve a S/N$>100$ spectrum. Afterward, we obtained a second set of $K$-band calibration files to correct the telluric standard star. The same process was repeated for each star in the sample. 

\subsection{Data reduction}

The data were reduced using the IDL-based package \texttt{Spextool v5.0.2}\footnote{\url{http://irtfweb.ifa.hawaii.edu/research/dr_resources/}} \citep{Cushing2004}. We first created normalized flat field images and wavelength calibration with the \texttt{xspextool} task. Then, we extracted the spectra of each star (young  sources and telluric standards) using the point source extraction configuration. To increase the S/N of the final spectra, we used \texttt{xcombspec} to combine the individual multi-order stellar spectra. Afterward, we used the \texttt{xtellcor} task \citep{vacca2003} to remove atmospheric absorption lines from the science spectra, and \texttt{xmergeorders} to merge multi-order spectra into a single continuous spectrum. We used \texttt{xcleanspec} to eliminate any deviant or negative pixels caused by imperfections in the infrared array. Finally, we continuum-normalized the $K2$  reduced spectra using a first-order broken power-law function with the  \texttt{specnorm}\footnote{\url{ftp://ftp.ster.kuleuven.be/dist/pierre/Mike/IvSPythonDoc/plotting/specnorm.html}} code.

\section{Stellar Parameter Measurements}
\label{sec:modeling}

We derive stellar parameters for sources in our sample using a synthetic spectral fitting technique that combines MARCS stellar atmosphere models \citep{Gustafsson2008}, the magnetic radiative transfer code \textsc{MoogStokes} \citep{Deen2013}, which is based on \textsc{MOOG} \citep{Sneden2012}, and atomic and molecular line data from the VALD3 \citep{Ryabchikova2015,Pakhomov2019} and HITEMP databases \citep{Rothman2010}.

More details of the modeling technique can be found in our previous work \citep{Flores2019,Flores2020,Flores2024}. Briefly, our fitting procedure consists of a two-step approach. In the first step, we varied five stellar parameters: effective temperature, surface gravity, mean magnetic field strength, infrared-veiling, and projected rotational velocity. We performed the fitting using six wavelength regions, one of which contains the CO overtone bandhead starting at 2.294~$\mu\mathrm{m}$. In the second step, we fixed the projected rotational velocity to the best-fit value obtained in the first step and refit the effective temperature, surface gravity, infrared-veiling, and mean magnetic field strength.

\begin{figure*}[t]
\centering

\begin{subfigure}[b]{0.48\textwidth}
    \centering
    \includegraphics[width=\linewidth]{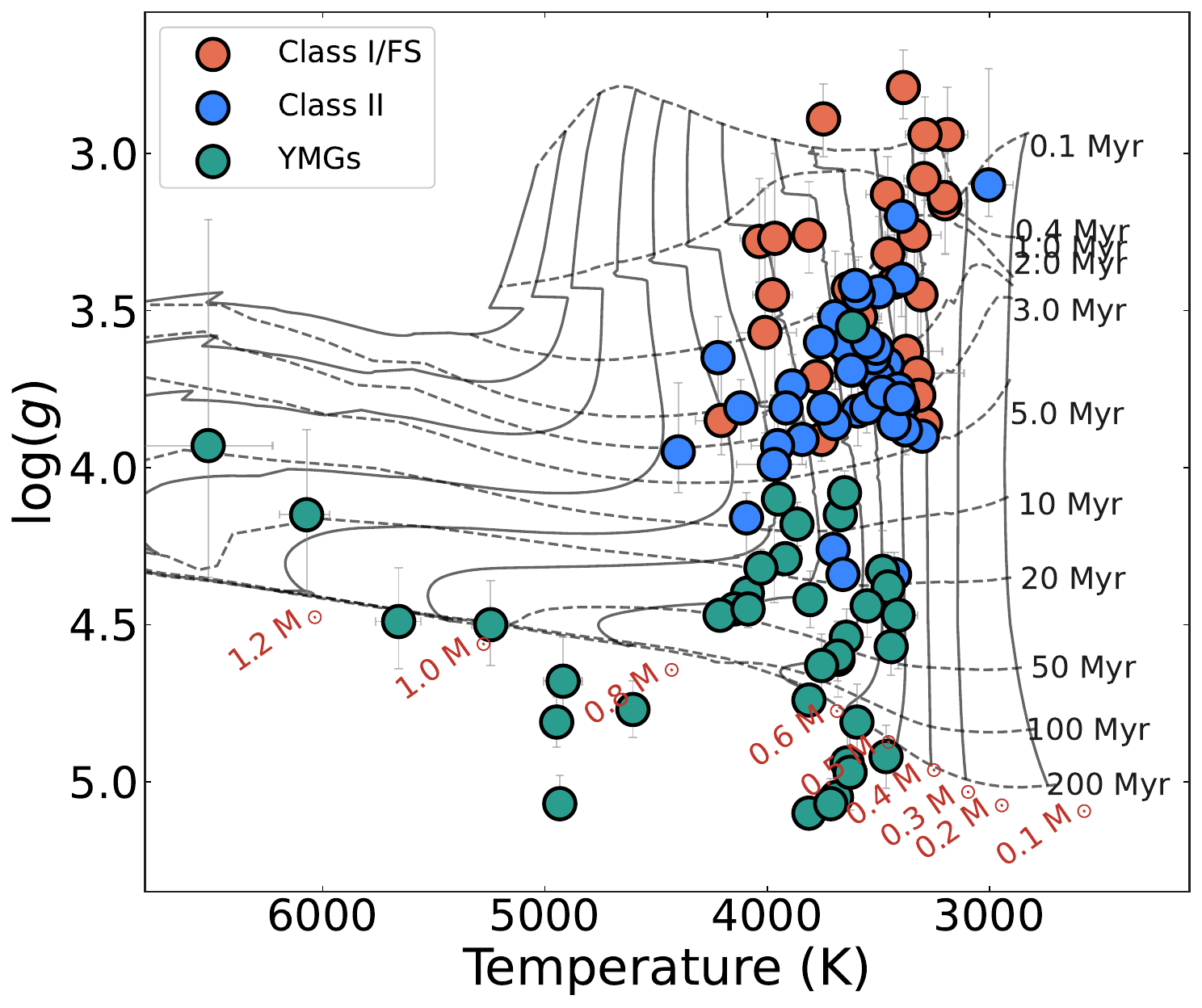}
    \caption{}
    \label{fig:HRD-a}
\end{subfigure}
\hfill
\begin{subfigure}[b]{0.48\textwidth}
    \centering
    \includegraphics[width=\linewidth]{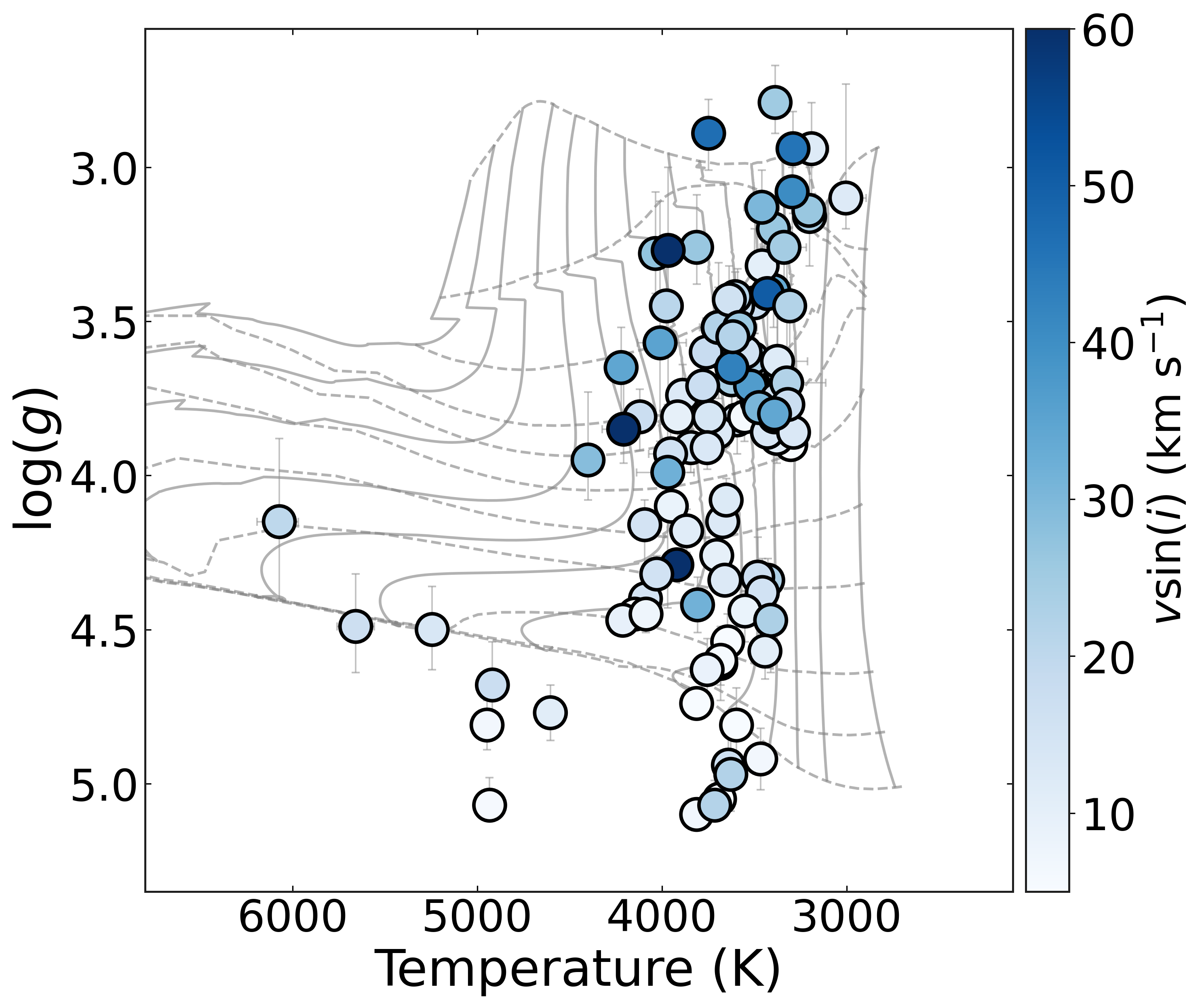}
    \caption{}
    \label{fig:HRD-b}
\end{subfigure}

\par\medskip

\begin{subfigure}[b]{0.48\textwidth}
    \centering
    \includegraphics[width=\linewidth]{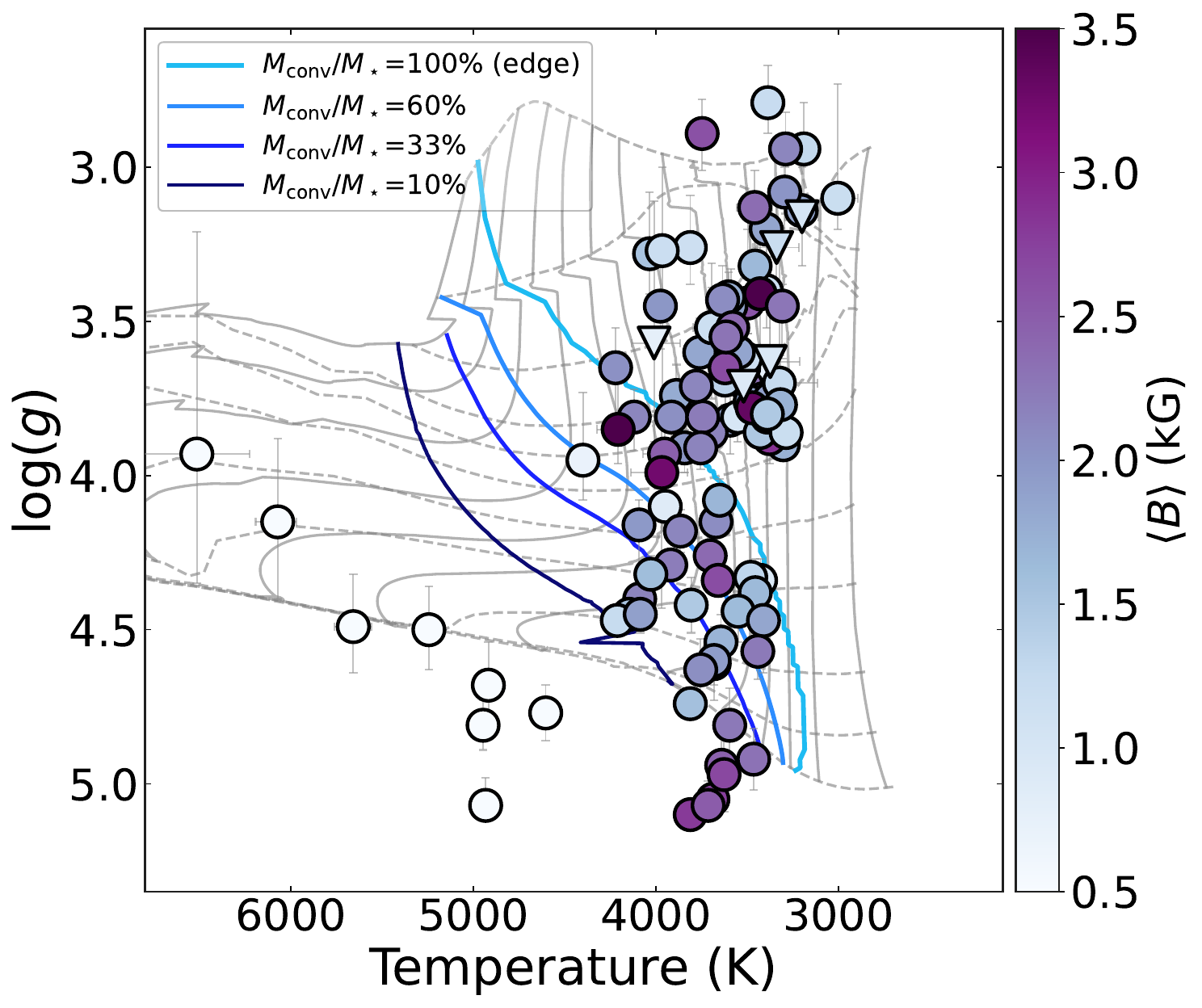}
    \caption{}
    \label{fig:HRD-c}
\end{subfigure}
\hfill
\begin{subfigure}[b]{0.48\textwidth}
    \centering
    \includegraphics[width=\linewidth]{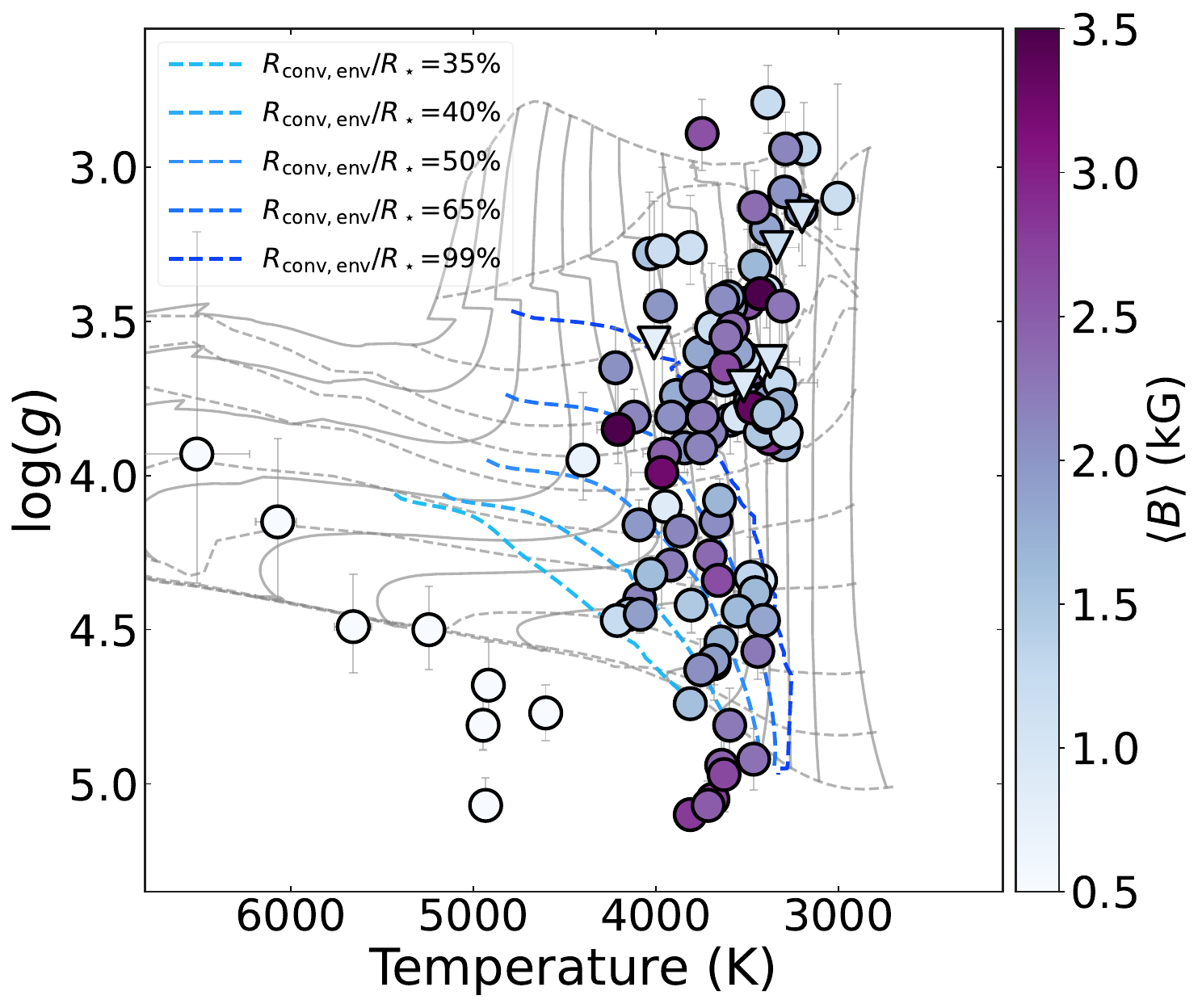}
    \caption{}
    \label{fig:HRD-d}
\end{subfigure}

\caption{In panel (a), we plot the 109 Class I, II, and III sources from our work in the theoretical HR diagram color-coded by their class type. Isochrones and mass tracks from the magnetic Feiden magnetic models (priv. communications) are also overplotted in all panels, ranging from 0.1 to 200 Myr old, and from 0.1 to 3.0 $M_\odot$, respectively. Panel (b) shows the measured projected rotational velocity for the stars in the HR diagram. In panel (c), we plot the HRD color-coded by magnetic field strength. We have included lines that separate fully convective to partially radiative stars (100\% line), and when 60\%, 33\%, and 10\% of the stellar masses are in the convective layers.  In panel (d), we show something similar to panel (b), but considering the star's convective radius from \citet{Feiden2016}. The line of 99\% means that the convective zone reaches 99\% depth of the stellar radius, followed by lines of 65\%, 50\%, 40\% and 35\%. We do not see a change in magnetic field strength or projected rotational velocity when stars transition between fully-convective to partially radiative. The magnetic field strength of the stars, however, fall below the detection limit when the convective envelopes have thinned below $\sim$35\% of their radius or when the convective layers are less than $\sim$10\% of the stellar mass.\label{fig:HRD-comparison}}

\end{figure*}

In both steps, we fitted the spectra using a Markov Chain Monte Carlo (MCMC) method implemented with the \texttt{emcee} package \citep{Foreman-Mackey2013}. We used 64 walkers and ran each chain for 2000 steps. The synthetic spectra were generated with \textsc{MoogStokes}, and to accelerate the interpolation across the model grid, we used the neural-network algorithm described in Lee et al. (submitted) which is further described in Appendix \ref{app:tables}.

For all sources, we fixed the microturbulence to $2.0~\mathrm{km~s^{-1}}$ and assumed solar metallicity. This assumption is supported by metallicity measurements in the relevant young populations: \citet{Almeida2009} measured $[{\rm Fe/H}]=0.04 \pm 0.05$ for 12 AB~Doradus members, \citet{Grilo2024} measured an average $[{\rm Fe/H}]=0.03 \pm 0.04$ for 80 FGK-type Pleiades members, and published measurements for $\beta$~Pic members are also close to solar, including HD~322990 with $[{\rm Fe/H}]=-0.01\pm0.08$ \citep{Almeida2009} and AU~Mic with $[{\rm Fe/H}]=+0.01\pm0.06$ \citep{Marfil2021}. For some of the hottest sources, the CO bandhead is weak or absent in the $K$-band spectra, making it difficult to constrain $v\sin i$ from our spectra alone. For these sources, we adopted projected rotational velocities from the literature and kept them fixed during the magnetic spectral fitting.

\section{Results} \label{sec:results}

\subsection{Stellar parameters of young stellar objects}
\label{sec:stellar_parameters_ymg}

The stellar parameters derived for the 72 Class~I/flat-spectrum and Class~II YSOs are presented in Table~\ref{table:Stellar_params_Class12} (Appendix~\ref{app:tables}), while the parameters for the 37 sources from young associations are presented in Table~\ref{table:Stellar_params_Class3} (Appendix~\ref{app:tables}). Thus, for the whole sample of 109 YSOs, we report the effective temperature, surface gravity, projected rotational velocity, and mean unsigned surface magnetic field, $\langle |B| \rangle$. These measurements extend our previous near-infrared Zeeman-broadening analysis younger to older, predominantly disk-less stars in nearby young moving groups and associations. The primary objective of this expanded sample is to place
the magnetic-field measurements on a common stellar-parameter scale, so that the
evolution of $\langle |B| \rangle$ can be compared with age, rotation, and the internal
structure predicted by pre-main-sequence evolutionary models.

Figure~\ref{fig:HRD-comparison} panel (a) shows the full sample in the theoretical
$\log g$--$T_{\rm eff}$ plane, together with magnetic evolutionary models of Feiden  
\citep[priv. commination, which are updated from][]{Feiden2016}. The new young-association stars occupy systematically higher surface gravities than the younger Class~I/flat-spectrum and Class~II sources, as expected for stars that have contracted for a longer time along pre-main-sequence evolutionary tracks. This progression is also seen in the median values for the associations; the TW~Hydrae association has a median $\log g = 4.33$ with a standard deviation of 0.31 dex, the $\beta$~Pictoris/32~Ori sample has a median $\log g = 4.51$ with a standard deviation of 0.25 dex, and the older Pleiades
and AB~Doradus samples reach median values of $\log g \simeq 4.8$ and
$\log g \simeq 4.7$, respectively. Thus, although the individual gravities show substantial scatter, the sample as a whole follows the expected increase in surface gravity from the youngest embedded sources to the older young-association stars, consistent with the use of surface gravity as a relative age indicator for young low-mass stars \citep{Connelley2026_letter}.




\begin{figure}[ht!]
\centering
  \includegraphics[height=0.8\textheight]{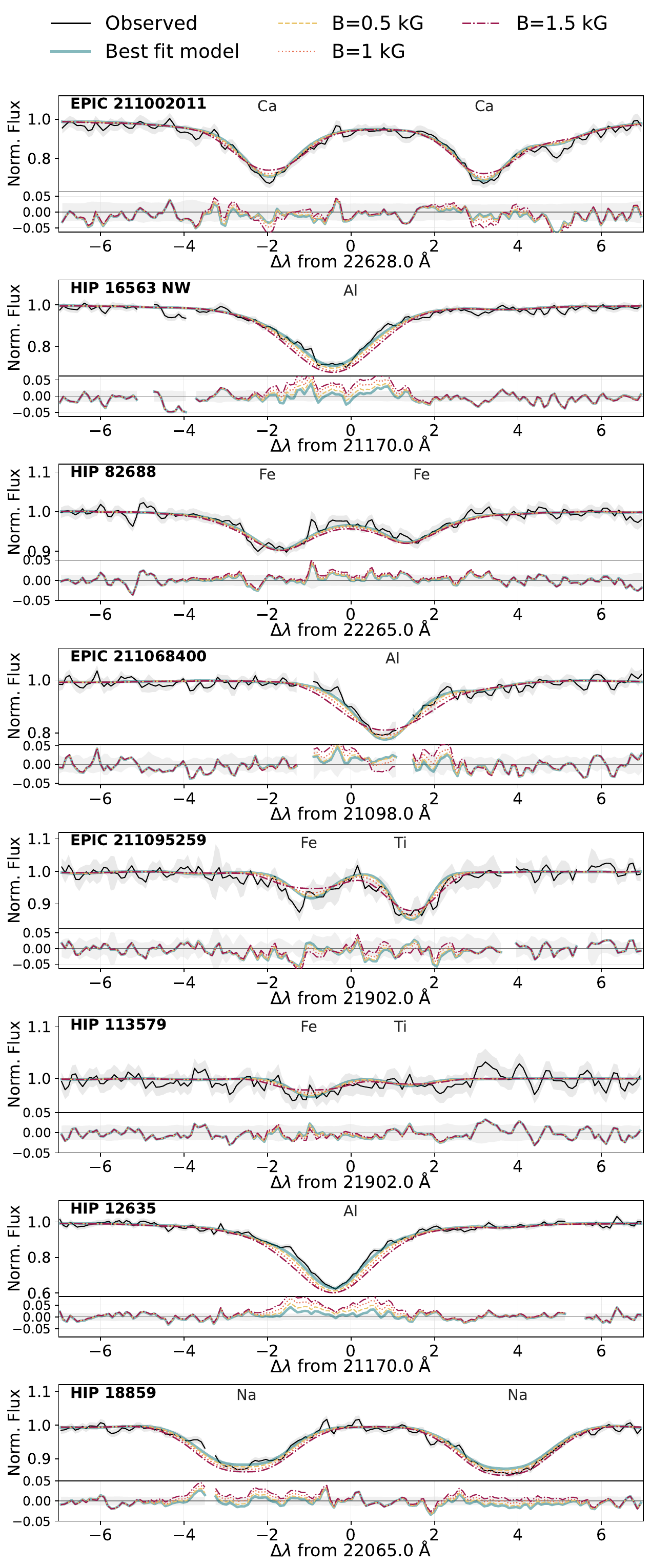}
\caption{
Diagnostic comparison for the weak-field sources. Black curves show the observed normalized spectra. Synthetic spectra were computed by holding $T_{\rm eff}$, $\log g$, and $v\sin i$ at their best-fit values while varying only the magnetic field strength. The faded cyan curve shows the best-fit model, while the colored curves show fixed-field models with $B=0.5$, $1.0$, and $1.5$ kG. The lower panel in each window shows the residuals.
}
\label{fig:weak_bfield_diagnostics}
\end{figure}

\begin{figure}[ht!]
\centering
  \includegraphics[height=0.81\textheight]{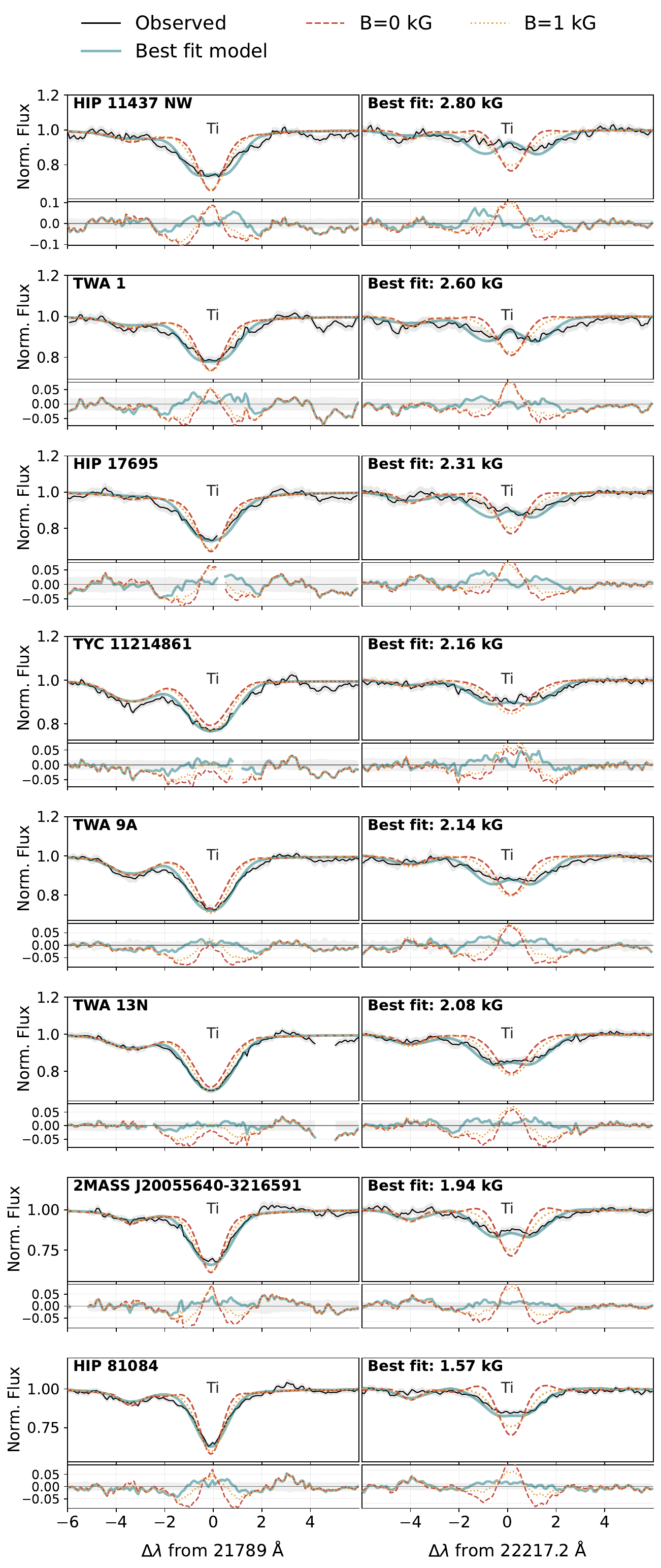}
\caption{
Diagnostic comparison for eight sources with strong magnetic fields. Black curves show the observed spectra, cyan curves show the best-fit models, and the dashed and dotted curves show
models with B = 0 and 1 kG, respectively. 
We show two 10 $\rm \AA$ windows centered on magnetically sensitive Ti lines. The lower panels show the residuals between the observed and synthetic
spectra, and the gray shading indicates the flux uncertainties.}
\label{fig:strong_bfield_diagnostics}
\end{figure}

We caution, however, that some sources have inferred $\log g$ values that are not fully consistent with the nominal ages of their kinematic groups. Part of this discrepancy may arise from the use of single-temperature photospheric models, since cool spots and multi-temperature surface components can bias stellar parameters inferred from high-resolution spectra, particularly in magnetically active young stars \citep[e.g.,][]{Perez-Paolino2025}. Additional sources of scatter may include unresolved multiplicity, no variations in the metallicity of the stars, a fixed micro-turbulence value, and remaining systematics in the spectral fits. This limitation becomes increasingly important at older ages: after $\sim 10$--$20$ Myr, the isochrones in the $\log g$--$T_{\rm eff}$ plane become closely spaced, so changes of only $\sim 0.1$--$0.2$ dex in $\log g$ can correspond to age differences of several tens of Myr or more. By contrast, comparable gravity uncertainties for the youngest Class~I/flat-spectrum and Class~II sources typically translate into much smaller absolute age differences.


For this reason, we use the evolutionary-model ages inferred from the $\log g$--$T_{\rm eff}$ plane only where they are informative. For sources in young associations, we adopt the literature ages of the associations and use the measured $T_{\rm eff}$ values, together with Feiden 2026 (private communication) magnetic stellar evolution models to estimate masses and internal-structure quantities (such as convective zone depths), which are presented in the last four columns of Tables 
\ref{table:Stellar_params_Class12} and \ref{table:Stellar_params_Class3}. In Appendix~\ref{app:gravity}, we test how internal structure changes when inferred using the measured gravities against those obtained from the adopted association ages.

\begin{figure*}[t]
\centering

\begin{subfigure}[b]{0.75\textwidth}
    \centering
    \includegraphics[width=\linewidth]{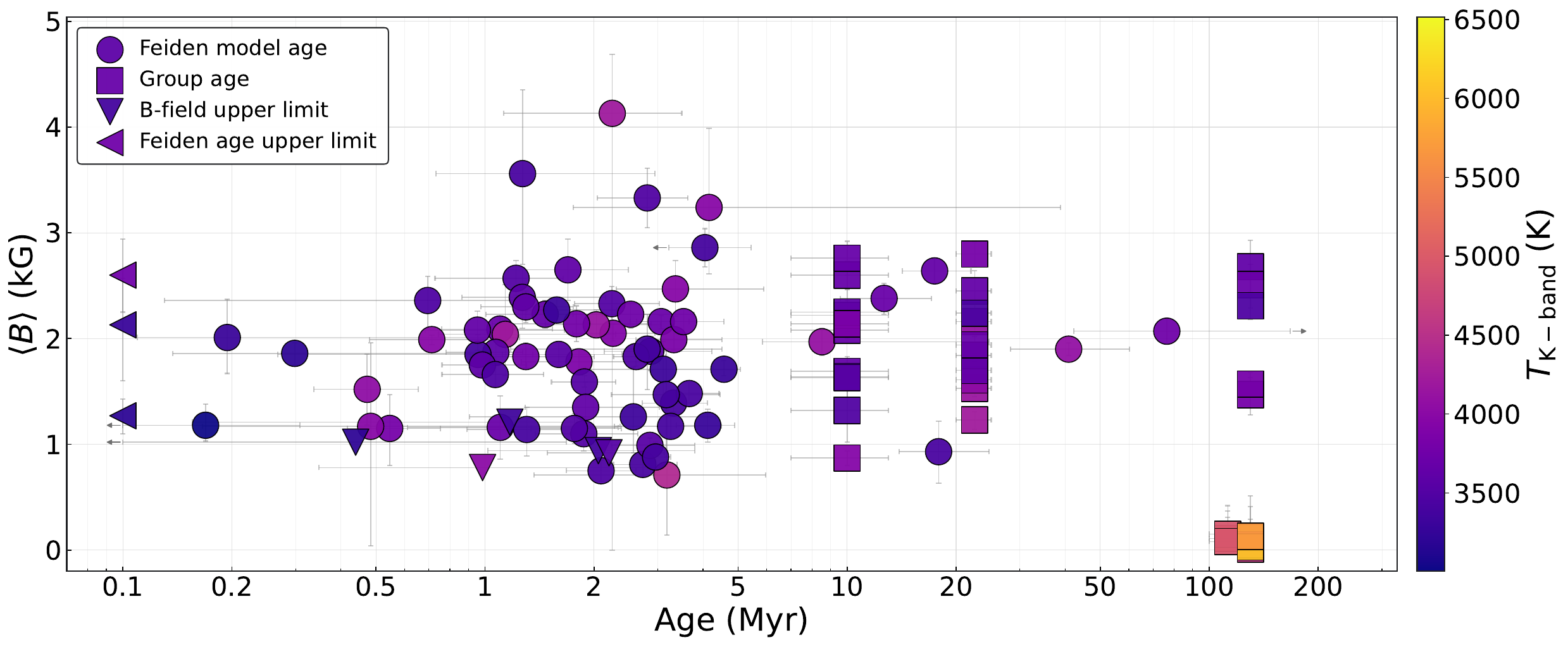}
    \caption{}
    \label{fig:HRD-a}
\end{subfigure}
\hfill

\par\medskip

\begin{subfigure}[b]{0.75\textwidth}
    \centering
    \includegraphics[width=\linewidth]{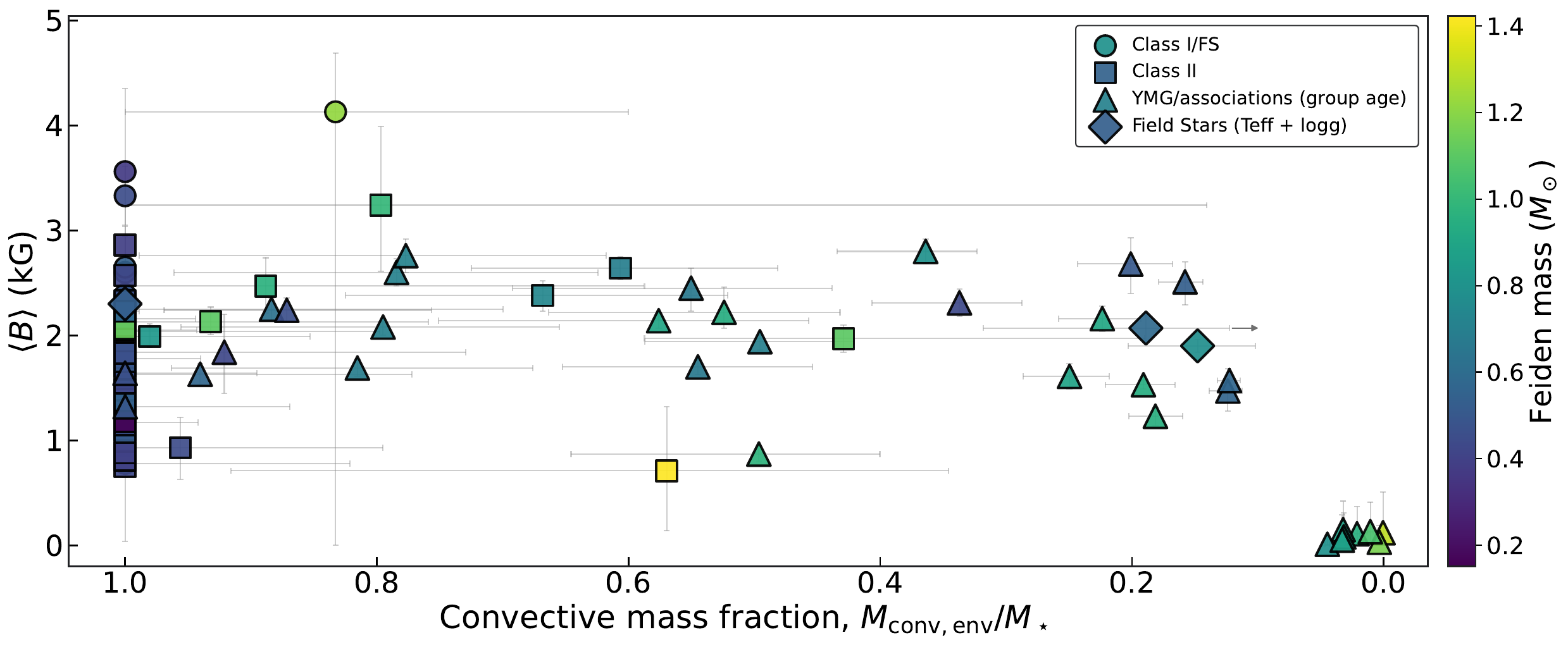}
    \caption{}
    \label{fig:HRD-c}
\end{subfigure}
\hfill
\caption{We plot the evolution of magnetic field strengths of our sources. (a) The magnetic field strength of almost all stars remains at the $\sim$kG level at any age, except for the hottest stars at ages of $\sim100$~Myr.
(b) Stars with convective mass fractions $\gtrsim$10\% are able to maintain strong magnetic fields.  Once the radiative core grows to the point that the convective mass is $\lesssim$10\% or the convective depth decreases to $\sim$30\%, the magnetic field is suppressed.  Many of the stars in our sample are fully convective, and these are at the left edge of the figure.  
\label{fig:evolution-with-temp}}
\end{figure*}


The young-association sample extends to higher effective temperatures than the
Class~I/flat-spectrum and Class~II samples, although the stellar-mass
distributions overlap substantially. The Class~I/flat-spectrum and Class~II
sources span approximately $0.2$--$1.2\,M_\odot$ and $0.15$--$1.4\,M_\odot$, respectively, while the young-association sample spans
approximately $0.43$--$1.29\,M_\odot$, with most objects below $\sim1\,M_\odot$. The higher temperatures reached by some Pleiades and AB~Doradus members, therefore, do not imply proportionally higher masses. Instead, they reflect the age-dependent evolution of pre-main-sequence stars; while younger objects are concentrated on the cooler, largely convective Hayashi portions of the tracks, older stars of comparable mass can develop radiative interiors and evolve toward higher $T_{\rm eff}$ along Henyey-like tracks.

Panel (b) of Figure~\ref{fig:HRD-comparison} shows the projected rotational
velocities of the combined sample in the $\log g$--$T_{\rm eff}$ plane. The
largest values are predominantly found among the youngest
Class~I/flat-spectrum sources, although TWA~6A is a notable exception, with
$v\sin i = 77.9~{\rm km\,s^{-1}}$ at the age of the TW~Hydrae association. The tendency toward higher $v\sin i$ at younger ages may be more pronounced than observed in our sample. Rapidly rotating Class~I/flat-spectrum and Class~II sources, particularly those with strong infrared veiling, were more
likely to be excluded because their broadened and shallow photospheric lines could not be modeled reliably. The younger subsamples are therefore incomplete toward objects with both high $v\sin i$ and strong veiling, implying that the observed contrast between the youngest and older populations is
likely a lower limit.

\subsection{Magnetic fields of young stellar objects}
\label{subsec:results_bfields}

Panels (c) and (d) of Figure~\ref{fig:HRD-comparison} show the
Class~I/flat-spectrum, Class~II, and young-association sources color-coded by
their mean unsigned surface magnetic-field strengths,
$\langle |B| \rangle$. All
stars cooler than $\sim4500$~K have measured fields stronger than
$\langle |B| \rangle \sim 0.7$~kG. In contrast, the eight sources
hotter than $\sim4500$~K have very weak fields, with
$\langle |B| \rangle < 0.2$~kG.

Because the identification of these weak-field objects is central to our
results, Figure~\ref{fig:weak_bfield_diagnostics} compares their observed
line profiles with synthetic spectra computed at different fixed magnetic-field
strengths. The non-magnetic stellar parameters were held at their best-fit
values while $\langle |B| \rangle$ was varied between 0.5 and 1.5~kG.
The kilogauss-field models produce broader line profiles than observed,
whereas the models with weak fields reproduce
the observed line profiles more closely. The low inferred field strengths therefore reflect the absence of the Zeeman broadening expected from kilogauss-level fields on the surfaces of the stars. In Figure~\ref{fig:strong_bfield_diagnostics}, we show examples of sources with strong magnetic fields. For these stars, the non-magnetic and 1~kG models do not reproduce the widths and depths of the magnetically sensitive Ti lines as well as the best-fit models. These examples illustrate the effect of the magnetic field on the observed spectra and contrast with the weak-field sources shown in Figure~\ref{fig:weak_bfield_diagnostics}

Panel (a) of Figure~\ref{fig:evolution-with-temp} shows that the typical
magnetic-field strength changes little during the first several tens of Myr.
The mean field strengths of the Class~I/flat-spectrum and Class~II samples are
approximately 2.0 and 1.8~kG, respectively. The TWA and
$\beta$~Pic/32~Ori samples have comparable mean field strengths of 1.93 and
1.95~kG. Thus, stars in these groups generally retain kilogauss-level fields
from ages of $\lesssim1$~Myr to ages of $\sim20$--$40$~Myr. The older
samples show a broader distribution: the three Pleiades sources have a mean
field strength of only 0.11~kG, meaning that they are un-detected, while the AB~Doradus sample contains both
kilogauss-field and weak-field stars.

\subsection{Magnetic field evolution}
\label{subsec:results_bfields}

The magnetic fields of cool stars are generally attributed to dynamo action,
in which motions of electrically conducting plasma convert kinetic energy into magnetic energy. Convection and rotation are central to this process, although the dynamo operating in young stars need not be identical to the solar interface dynamo. Observations and numerical simulations show that rotationally influenced convection can generate strong, kilogauss-level magnetic fields even in the absence of a tachocline, as is the case for fully convective pre-main-sequence stars \citep[e.g.,][]{Browning2008}. 


We first inspect the location the young stars and their magnetic field strengths relative to the internal-structure boundaries from panels (c) and (d) of
Figure~\ref{fig:HRD-comparison}. In panel (c), the model curves mark the
fully convective boundary and convective mass fractions of 60\%, 33\%, and
10\%. Panel (d) shows the corresponding boundaries at convective-envelope
radial depths of 90\%, 70\%, 50\%, and 35\% of the stellar radius.
Kilogauss-level fields are found in both fully convective stars and stars that
have already developed radiative cores. The appearance of a radiative core
therefore does not coincide with an immediate decrease in
$\langle |B| \rangle$.

Instead, the weak-field measurements are concentrated among stars with the
smallest convective envelopes. As depicted in Figure \ref{fig:evolution-with-temp}, all the sources with
$M_{\rm conv}/M_\star < 0.1$ have undetected magnetic fields with model values of $\langle |B| \rangle < 0.2$~kG. The same sources have convective-envelope radial depths $R_{conv}/R_\star<0.35$. The small number of sources in this region prevents us from
determining a more precise transition or fitting a functional dependence between
$\langle |B| \rangle$ and convective-envelope size. Nevertheless, the data
show that strong fields persist over a broad range of ages and internal
structures, while most stars with the thinnest convective envelopes have weak or undetected fields.

\begin{figure*}[ht!]
\centering
\includegraphics[width=0.49\textwidth]{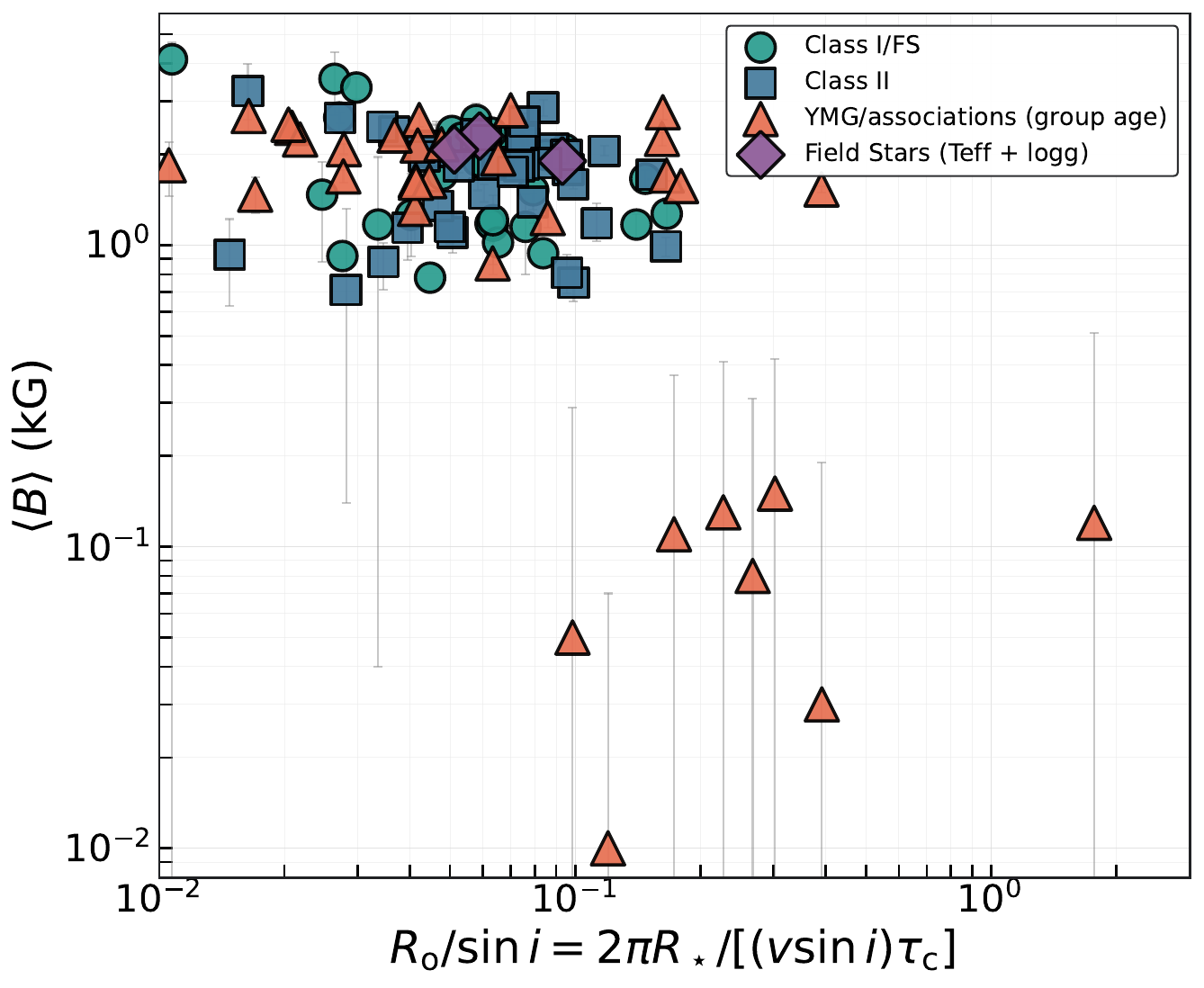}\hfill
\includegraphics[width=0.49\textwidth]{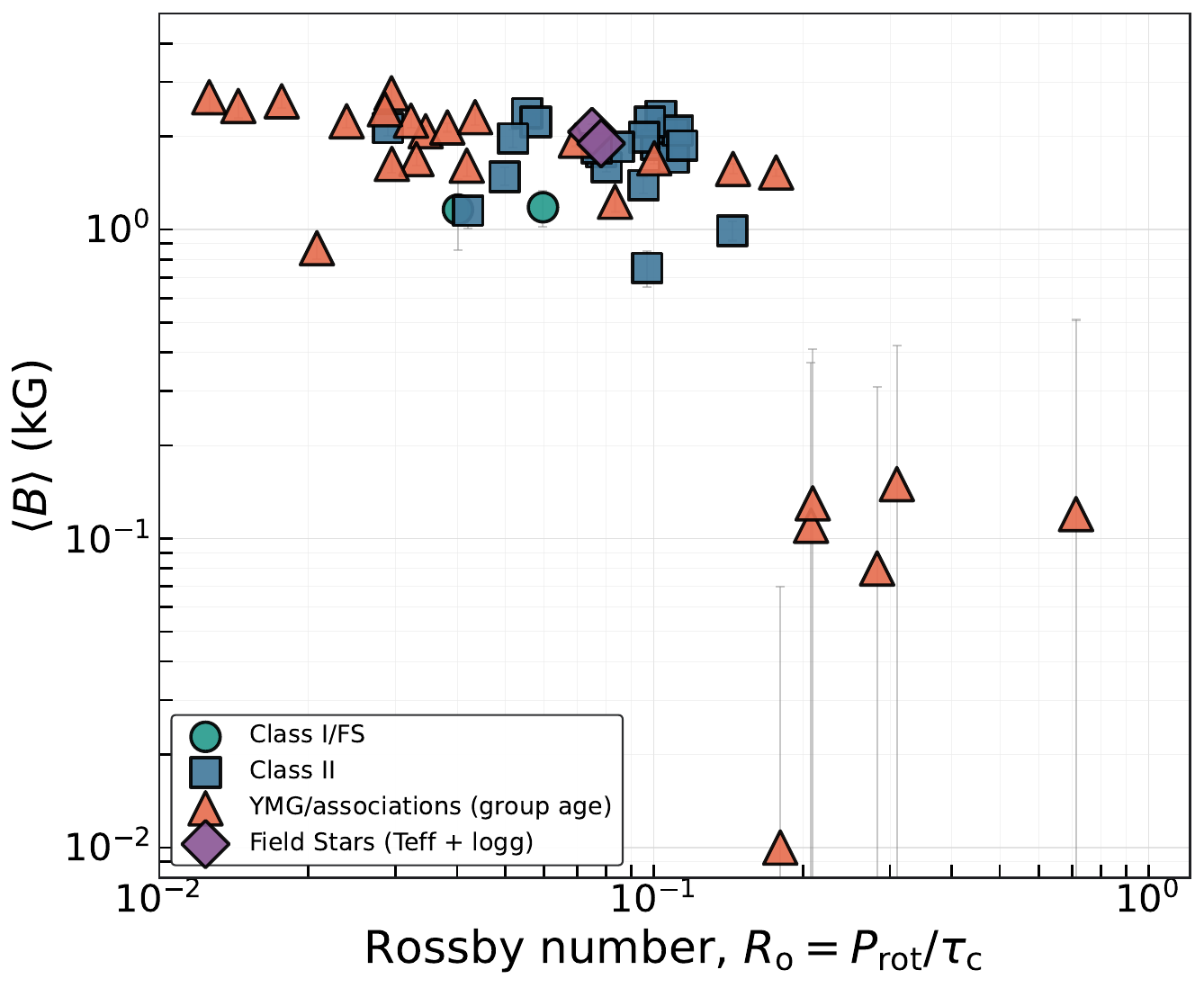}
\caption{Measured magnetic field strength as a function of the upper limit of Rossby number $R_o/v\sin{i}$ in panel (a), and Rossby number $R_o$ in panel (b). The upper limit for the Rossby numbers in panel (a) were calculated using our measured $v\sin{i}$ and the stellar radius from the Feiden magnetic models.  The Rossby numbers in panel (b) were derived from literature rotation periods. The magnetic fields of most stars (especially the Class I/FS and II sources) are in the saturated regime of magnetic activity, i.e., $R_o \lesssim 0.1$. There is a large scatter in the surface magnetic field strength of the stars at lower Rossby numbers.  \label{fig:B-field_vs_Rossby}}
\end{figure*}

A quantity that combines the two key ingredients of a magnetic dynamo—convection and rotation—is the Rossby number, defined as:

\begin{equation}
R_{\rm o}=\frac{P_{\rm rot}}{\tau_{\rm c}},
\end{equation}

where $P_{\rm rot}$ is the rotation period and $\tau_{\rm c}$ is the convective turnover time. It is expected that the Rossby number decreases with increasing magnetic activity and mean surface field strength. However, below a characteristic value of $R_{\rm o}\sim0.1$, lower Rossby numbers produces little or no further increase in magnetic activity. This behavior is generally referred to as the saturated
rotation--activity, or magnetic saturation, regime
\citep[e.g.,][]{Reiners2009,Wright2011}. In particular, T~Tauri stars are commonly located within this regime
\citep[e.g.,][]{Johns-Krull2007,Grankin2013}.


Since not all the stars in our sample have measured rotation periods, we calculate a `rotation-projected' Rossby number for 108 out of the 109 sources in our sample using the relation below,

\begin{equation}
\frac{R_{\rm o}}{\sin i}
 =
 \frac{2\pi R_\star}
 {(v\sin i)\tau_{\rm c}},
\end{equation}

where the turnover times and radii come from the magnetic
evolutionary models. The missing source, Elias 2-32, falls outside the evolutionary model grid, preventing us from estimating its convective turnover time. For stars with measured literature rotation periods (mostly Class II and sources in YMG and associations), we calculated $R_{\rm o}$ directly. Both of these measurements are shown in Figure \ref{fig:B-field_vs_Rossby}. The periods are collected from photometric studies, including \citet{Artemenko2012}, \citet{Lawson2005}, \citet{Messina2010,Messina2017,Messina2017b}, \citet{Alencar2018}, \citet{Biddle2018}, \citet{Davies2019}, \citet{Morris2020}, \citet{MessinaMonard2022}, and \citet{Yamashita2024}. For TWA~23, we adopt the period attributed to the primary component by \citet{MessinaMonard2022}. 

In the left panel of Figure \ref{fig:B-field_vs_Rossby}, we see that most sources, including all Class~I/flat-spectrum and Class~II objects, have $R_{\rm o}/\sin{i} < 0.2$. Thus, they lie in the saturated regime of magnetic activity, where we observe no clear correlation between $\langle |B| \rangle$ and the rotation-projected Rossby number. The right panel shows a similar result but includes fewer sources for which Rossby numbers could be directly calculated. In this case, we observe a clear transition from strong to weak magnetic fields at $R_{\rm o} \sim 0.2$.

Therefore, our results suggest that low Rossby numbers are associated with the strong magnetic fields observed in most young stars, whereas weak-field objects tend to occupy the higher-Rossby-number regime. However, it is important to note that the Rossby number is not entirely independent of stellar internal structure. As the convective envelope becomes thinner, the convective turnover time decreases, leading to an increase in the Rossby number even if the stellar rotation period remains nearly unchanged. Consequently, the weak-field stars occupy both the high-$R_{\rm o}$ and thin-convective-envelope regions of our sample.

\section{Discussion}
\label{sec:discussion}


\subsection{Convective thinning vs. Rossby number as a limit for strong B-field generation}
\label{subsec:discussion_rotation}

\begin{table*}[t]
\centering
\caption{Two-sample KS comparison of the weak- and strong-field populations.}
\label{tab:predictors}
\begin{tabular}{lccccc}
\hline\hline
Quantity & $N_{\rm weak}$ & $N_{\rm strong}$ & KS $D$ & KS $p$ & Separating interval \\
\hline
$M_{\rm conv}/M_\star$ & 8 & 95 & 1.000 & $4.21\times10^{-12}$ & $0.045$--$0.123$ \\
$R_{\rm conv}/R_\star$ & 8 & 95 & 1.000 & $4.21\times10^{-12}$ & $0.294$--$0.344$ \\
$\tau_c$ (d) & 8 & 95 & 1.000 & $8.41\times10^{-12}$ & $29.4$--$51.6$ \\
$R_{\rm o}/\sin i$ & 8 & 95 & 0.853 & $2.71\times10^{-6}$ & -- \\
$v\sin i$  & 8 & 95 & 0.379 & $1.88\times10^{-1}$ & -- \\
$R_{\rm o}$ & 7 & 46 & 1.000 & $1.30\times10^{-8}$ & $0.1766$--$0.1800$ \\
\(P_{\rm rot}\)  & 7 & 46 & 0.298 & 0.554 & -- \\
\hline
\end{tabular}
\tablefoot{Weak and strong fields are defined by fitted values $\leq0.7$ and $>0.7$~kG, respectively. Five large magnetic-field upper limits that cannot be classified at this boundary are excluded. The period subset includes stars with period values rather than upper limits; the projected Rossby proxy is also evaluated for those same stars. $D$ is the maximum absolute difference between the empirical cumulative distributions. Where the groups are completely separated, the final column gives the interval between the nearest observed values in the two groups.}
\end{table*}

\begin{figure*}[h]
\centering
\includegraphics[width=0.9\textwidth]{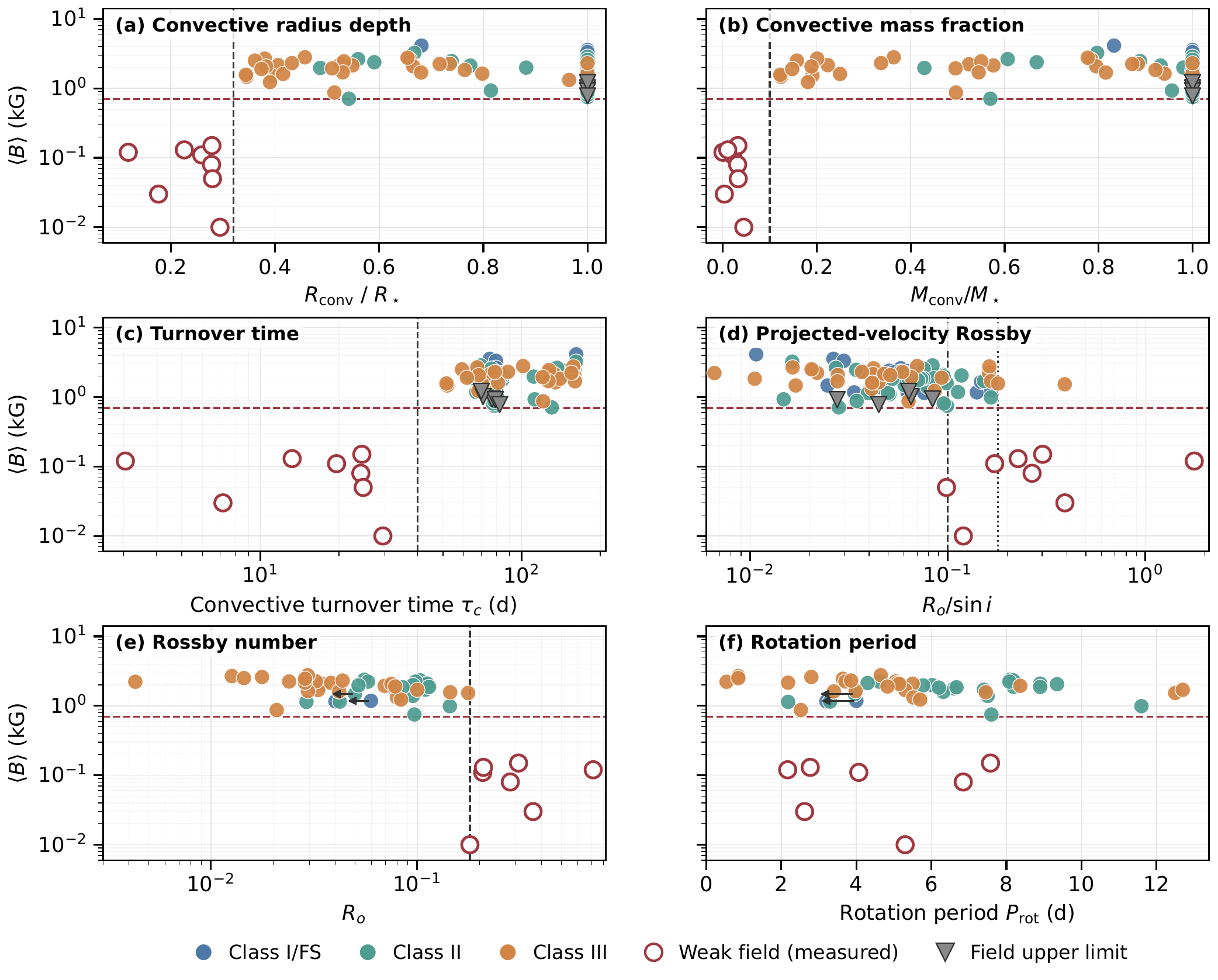}
\caption{
Mean magnetic-field strength as a function of (a) convective-envelope radial depth divided by stellar radius, (b) convective mass fraction $M_{\rm conv}/M_\star$, (c) convective turnover time $\tau_c$, (d) the projected-velocity Rossby proxy $2\pi R_\star/[(v\sin i)\tau_c]$, (e) the period-based Rossby number $P_{\rm rot}/\tau_c$, and (f) rotation period $P_{\rm rot}$. Panels (a)–(d) include 108 of the 109 sources with available model quantities: 103 magnetic-field measurements and five upper limits, plotted as downward gray triangles at the reported limits. Panels (e)–(f) show the 55 sources with  period values. Filled circles denote measured fields above 0.7 kG and are colored by evolutionary class; open red circles denote measured fields at or below 0.7 kG. The horizontal red dashed line marks 0.7 kG. Vertical black dashed guides mark the division between strong and weak magnetic field sources. All magnetic-field axes are logarithmic, as are the horizontal axes in (c)–(e). Error bars are omitted for clarity. \label{fig:internal-vs-rossby}}
\end{figure*}

A natural question to ask is, what determines the sharp drop in the magnetic field strength for sources in our sample? is the thinning of convective envelopes or the change from the saturated to non-saturated regime of magnetic activity?. As mentioned in \ref{subsec:results_bfields}, the Rossby number is linked to the thinning of the convective envelope as the $\tau_c$ convective turn-over time scales with the depth of the convective radius. In Figure \ref{fig:internal-vs-rossby}, we compare metrics associated to the envelope thinning such as the convective radius depth and convective mass in panels (a) and (b). The convective turnover time, and Rossby number over $v\sin{i}$ are shown in panels (c), and (d), while Rossby number $P_{rot}$/$\tau_c$ and rotation periods, calculated only for a sub-sample are shown in panels (e) and (f).

To compare the distributions of the weak- and strong-field sources, we use the two-sample Kolmogorov--Smirnov (KS) statistic \citep{Smirnov1948} for convective mass fraction and radial depth, turnover time, projected Rossby number, rotation period, and $v\sin i$. Following the division in Figure~\ref{fig:internal-vs-rossby}, we define weak and strong fields as $\langle|B|\rangle\leq0.7$ and $>0.7$~kG, respectively. The larger sample includes eight weak- and 95 strong-field measurements; five upper limits that cannot be assigned to either group are excluded. The two-sided probabilities are calculated from exact permutations of the group labels, accounting for tied values.

Table~\ref{tab:predictors} shows that the convective mass fraction, radial depth, and turnover time each yield $D=1$, indicating complete separation between the weak- and strong-field sources in our sample. In contrast, the projected Rossby number and $v\sin i$ show overlapping distributions. However, for the 53 sources with measured rotation periods, the Rossby number provides complete separation between the seven weak-field and 46 strong-field sources ($D=1$, $p=1.30\times10^{-8}$).

To investigate whether this separation is driven primarily by rotation or convection, we compared the distributions of rotation periods and convective turnover times for the same 53 sources. While the rotation periods show no statistically significant difference between the two populations ($D=0.298$, $p=0.554$), the convective turnover times show complete separation. These results suggest that the observed separation in Rossby number is primarily associated with differences in convective turnover time rather than rotation period. This finding further supports the association between stellar internal structure and magnetic field strength. As the convective envelope becomes thinner, the convective turnover time decreases, increasing the Rossby number even if the rotation period remains nearly unchanged. Thus, the weak-field stars occupy both the high-Rossby-number and thin-convective-envelope regions of our sample.

This does not necessarily imply that rotation plays no role in the generation of magnetic fields. The established rotation--activity relation suggests that rotation and convection together influence magnetic dynamo activity, while changes in the structure of the convective envelope may also affect the operation or efficiency of the dynamo. Our results indicate that convective properties provide a stronger empirical distinction between the weak- and strong-field populations, although their respective physical contributions cannot yet be fully disentangled. Observations spanning a range of rotation periods at similar convective envelope depths, and a range of envelope depths at similar rotation periods, will be necessary to distinguish these effects.

\subsection{Internal-structure dependence of the mean surface magnetic field}
\label{subsec:discussion_internal_structure}

\begin{figure*}[ht!]
\centering
\includegraphics[width=0.8\textwidth]{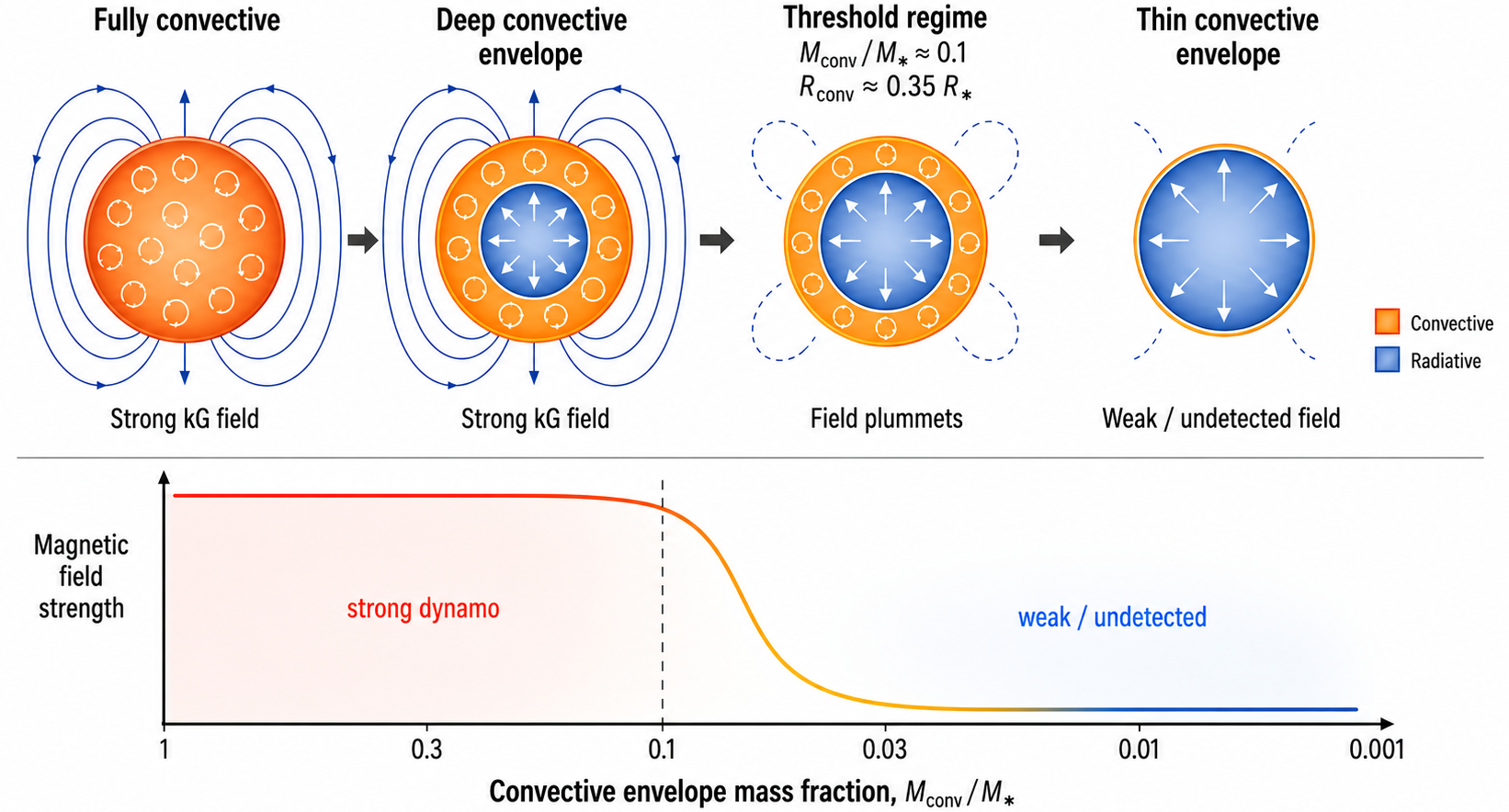}
\caption{
Schematic interpretation of the relationship between stellar internal structure and surface magnetic-field strength. From left to right, the convective envelope becomes progressively thinner as the radiative interior grows. Fully convective stars and stars with deep convective envelopes sustain strong, kilogauss-level magnetic fields, whereas the field strength decreases sharply near the inferred transition at $M_{\rm conv}/M_{\star} \sim 0.1$, corresponding approximately to a convective-envelope radial extent of $R_{\rm conv}/R_{\star} \sim 0.35$. Stars with thinner convective envelopes predominantly show weak fields or nondetections. Orange and blue denote convective and radiative regions, respectively. The lower panel provides a qualitative representation of the observed decline in mean surface magnetic-field strength, $\langle |B| \rangle$. \label{fig:schematic-fig}}
\end{figure*}

We find that the decline in mean unsigned surface magnetic-field strength is more closely associated with the thinning of the convective envelope or changes in internal structure than with age, rotational velocity, or stellar mass alone. Fully convective stars
and stars with substantial convective envelopes retain kilogauss-level fields
over more than two orders of magnitude in age. By contrast, the weak-field
objects are concentrated among the hotter, more evolved stars for which the
evolutionary models predict the smallest convective envelopes. Age and mass
remain relevant because they determine the rate at which the stellar interior
evolves, but neither quantity separates the strong- and weak-field populations
as directly as the inferred convective-envelope properties.

An important implication is that the initial formation of a radiative core is
not sufficient to produce an immediate decline in the mean surface field.
Several partially radiative stars in our sample retain fields of
$\langle |B| \rangle \sim 1$--$3$~kG. The decrease in field strength instead
appears at a later evolutionary stage, when the convective envelope has been
reduced to approximately
$M_{\rm conv}/M_\star \lesssim 0.1$ or to a radial depth of
$R_{\rm conv}/R_\star \lesssim 0.35$. This distinction suggests that a dynamo
capable of producing strong surface fields can continue to operate after the development of a radiative interior, provided that the remaining convective envelope is sufficiently extended. 

Figure~\ref{fig:schematic-fig} illustrates this interpretation, showing how fully convective stars and those with deep convective envelopes are associated with strong mean surface fields, while stars with the thinnest convective envelopes generally exhibit weak or undetected fields. Previous work on pre-main-sequence stars has also connected the magnetic properties to changes in their internal structure.
\citet{Gregory2012} proposed that the development and subsequent growth of a
radiative core should alter the large-scale magnetic topology of young stars.
\citet{Villebrun2019} found that magnetic detections among intermediate-mass T~Tauri stars were strongly concentrated in objects with substantial outer
convective envelopes. Approximately 90\% of their magnetic stars had
convective envelopes extending through more than $\sim25\%$ of the stellar
radius and containing more than $\sim2\%$ of the stellar mass.

The characteristic envelope fractions identified in our sample are somewhat
larger than those reported by \citet{Villebrun2019}. Yet, the two
studies cover different stellar-mass and age ranges, use different
evolutionary models, and employ magnetic diagnostics with different
sensitivities. Moreover, the number of stars in our sample with very thin
convective envelopes remains small. The values
$M_{\rm conv}/M_\star \sim 0.1$ and
$R_{\rm conv}/R_\star \sim 0.35$ should therefore be regarded as approximate
empirical locations of the observed transition rather than as precisely
determined critical boundaries.


\subsection{Large-scale versus total surface magnetic fields}
\label{subsec:discussion_field_scales}

The magnetic evolution inferred from our Stokes~$I$ measurements differs from
that reported by studies of large-scale magnetic fields. Zeeman broadening in
Stokes~$I$ is sensitive to the mean unsigned surface field,
$\langle |B| \rangle$, including magnetic structures on a broad range of
spatial scales. By contrast, Zeeman--Doppler imaging uses Stokes~$V$
polarization to recover the large-scale vector field,
$\langle |B_V| \rangle$. Opposite-polarity structures can cancel in
disk-integrated polarization, and therefore only a fraction of the total
surface flux is recovered in Stokes~$V$
\citep[e.g.,][]{Donati2009,Kochukhov2021,Drouglazet2026}.

Large-scale field measurements show a pronounced decline with stellar
evolution. \citet{Vidotto2014} found
$\langle |B_V| \rangle \propto t^{-0.655\pm0.045}$ for non-accreting stars, and \citet{Folsom2016,Folsom2018} found a continuing decrease in large-scale field strength from the pre-main sequence through ages of several hundred Myr. In contrast, our results show that stars with substantial convective envelopes
can retain kilogauss-level total fields for tens to approximately one hundred
Myr. The decline of the large-scale field therefore do not correspond to an
immediate weakening of the total surface field.

The combined Stokes~$I$ and Stokes~$V$ results are consistent with a possible
two-stage magnetic evolution. During the first stage, the development of a
radiative core may alter the geometry and characteristic spatial scale of the
surface field. Using starspot morphology as a proxy for magnetic topology,
\citet{Perez-Paolino2025} found evidence that the formation of a radiative core
coincides with a transition from largely axisymmetric configurations to
non-axisymmetric fields dominated by smaller-scale structures. Such a
reorganization would increase magnetic-flux cancellation in Stokes~$V$ and
could reduce the recovered large-scale field, $\langle |B_V| \rangle$, while
leaving the total unsigned field measured through Stokes~$I$ at the kilogauss
level. During a later stage, when the convective envelope becomes sufficiently
thin, the total unsigned surface field also declines. In this interpretation,
changes in the large-scale topology precede the disappearance of the strong
total surface field.

This large difference between the polarized and unpolarized fields suggests (a) that the magnetic topology of the stars significantly changes between both time-scales \citep{Kochukhov2019}, and (b) that the reconfiguration of the fields produces a larger flux cancellation effect. These new results for low-mass young stars agree with recent results of fully-convective to partially radiative M-dwarfs \citep{Kochukhov2021}. Thus, for low-mass young stars, we interpret that the decrease in large scale magnetic field strength $\langle B_V \rangle$ is not caused by a general weakening of the total surface magnetic field strength $\langle B \rangle$, but instead by the re-arrangement of large scale fields which causes further flux cancellation in $\langle B_V \rangle$.

\section{Summary}
\label{sec:summary}
We have obtained iSHELL \textit{K}-band observations of 37 sources most of them Class~III pre-main sequence stars from the TW~Hydrae association, the $\beta$-Pictoris moving group, the Pleiades, and the AB Doradus moving group, spanning ages between $\sim$15 and $\sim$130 Myr. We used a magnetic radiative transfer code to derive the magnetic field strength of the stars along with other stellar parameters such as temperature, gravity, and projected rotational velocity. We combined this sample with 72 previously analyzed Class~I/flat-spectrum and Class~II sources, resulting in 109-star sources spanning ages from $<0.1$ to $\sim130$~Myr. With such a sample we investigated the the evolution of magnetic fields in low-mass stars.
A summary of our findings are as follows:

\begin{enumerate}
\item Strong total surface magnetic fields persist over a broad range of stellar ages and masses. Most stars in the sample have mean unsigned fields of approximately $1$--$3$~kG, from the embedded protostellar phase through the ages of the TW~Hydrae and $\beta$~Pictoris populations. Kilogauss-level fields are also present among lower-mass members of the older AB~Doradus sample. Age alone therefore does not determine whether a young star retains a strong surface magnetic field.

\item  Neither stellar mass nor rotation directly determines the mean unsigned surface magnetic-field strength in this young stellar sample. Stars with overlapping masses exhibit substantially different field strengths, and kilogauss-level fields occur across a broad mass range. Likewise, we find no clear correlation between $\langle |B| \rangle$ and projected rotational velocity. Most sources for which Rossby numbers or upper limits can be estimated lie in or near the saturated rotation--activity regime, yet their magnetic-field strengths show considerable scatter. Rapid rotation therefore appears to place young stars in a regime of efficient magnetic activity, but it does not uniquely determine the strength of the total surface field.

\item Strong fields of approximately $1$--$3$~kG occur in both fully convective stars and in stars that have already developed radiative cores. The transition from a fully convective to a partially radiative interior therefore does not produce an immediate decline in the total unsigned surface field. A dynamo capable of sustaining kilogauss-level fields can continue to operate after radiative-core formation, provided that the remaining convective envelope is sufficiently large.

\item The weakest fields are concentrated among stars with the thinnest modeled convective envelopes. All stars in our sample with
$M_{\rm conv}/M_\star < 0.1$ have best-fit magnetic-field strengths below $0.2$~kG. In terms of radial structure, the decline is bracketed at convective-envelope depths of
$R_{\rm conv}/R_\star \lesssim 0.35$. Stars with shallower envelopes predominantly have weak fields, whereas some stars near the upper end of this interval still retain kilogauss-level fields. These values should be regarded as approximate empirical locations of the transition rather than precisely determined critical thresholds because only a small number of objects currently sample this region.

Both the convective turnover time and the Rossby number show a strong association with magnetic-field strength. For the stars with measured rotation periods, both quantities completely separate the weak- and strong-field populations, whereas the rotation periods alone do not show a statistically significant difference between the two groups . Since the Rossby number depends on both rotation period and convective turnover time, these results suggest that the observed separation in Rossby number is primarily associated with changes in convection rather than differences in stellar rotation. This further supports the importance of stellar internal structure in the evolution of magnetic-field strength, although an independent role of rotation in the underlying dynamo cannot be ruled out.

\item The persistence of strong unsigned magnetic field strengths $\langle |B| \rangle$ after radiative-core formation contrasts with the decline and increasing complexity reported for large-scale Stokes~$V$ fields $\langle |B_V| \rangle$. Together, these findings support a two-stage picture of magnetic evolution. The development and growth of a radiative core may first reorganize the field into smaller-scale and more complex structures, reducing the magnetic flux recovered through polarized measurements without substantially weakening the total unsigned field. The total surface field then declines at a later evolutionary stage, once the outer convective envelope becomes sufficiently thin.

\end{enumerate}

Additional observations are needed to establish whether this decline is abrupt or gradual and to separate the effects of internal structure and rotation. The most informative sample would include stars spanning a range of convective-envelope sizes at similar masses and Rossby numbers, together with stars spanning a range of rotation rates at similar internal structures. Contemporaneous Stokes~$I$ and Stokes~$V$ measurements of objects near
$M_{\rm conv}/M_\star \sim 0.1$ and
$R_{\rm conv}/R_\star \sim 0.30$--$0.35$ would provide a direct test of how the strength and topology of stellar magnetic fields respond to the thinning of the convective envelope.

\begin{acknowledgements}
We acknowledge the help of Gregory Feiden, who shared his most recent stellar evolutionary models with us.  Christian Flores acknowledges support from ANID -- Millennium Science Initiative Program -- Center Code NCN2024\_001. Christian Flores and Alice Zurlo acknowledge that this is a "Proyecto financiado por GENCI UDP, InES Género ANID, código INGE 230004. C. Flores, M. S. Connelley, and E. Lee acknowledge support from the NASA Infrared Telescope Facility, which is operated by the University of Hawaii under contract 80HQTR24DA010 with the National Aeronautics and Space Administration. The technical support and advanced computing resources from University of Hawaii Information Technology Services -- Cyberinfrastructure, funded in part by the National Science Foundation MRI award $\# 1920304$, are gratefully acknowledged. We are particularly grateful to the iSHELL team for all the help provided during the data reduction process. This research has made use of NASA's Astrophysics Data System Bibliographic Services. This research has made use of the SIMBAD database, operated at CDS, Strasbourg, France. This work has made use of the VALD database, operated at Uppsala University, the Institute of Astronomy RAS in Moscow, and the University of Vienna. This work is based on observations obtained at the NASA Infrared Telescope Facility (IRTF). The software used in this work includes \textsc{MoogStokes}. We are grateful to the anonymous referee for a thorough and constructive review that helped improve the clarity and accuracy of the paper
\end{acknowledgements}

%



\bibliographystyle{aa}
\bibliography{sample631}



\begin{appendix}
\onecolumn

\section{Supplementary tables}
\label{app:tables}

This appendix presents the complete observational and stellar-parameter information used in this work. Table~\ref{table:observing_table} lists the observing log for the 37 sources from young moving groups and associations, including the source identifiers and relevant observing information. Table~\ref{table:Stellar_params_Class12} provides the stellar and internal-structure parameters adopted for the Class~I/flat-spectrum and Class~II sources, while Table~\ref{table:Stellar_params_Class3} presents the corresponding measurements and model-derived quantities for the Class~III sample. Together, these tables contain the parameters used to construct the combined 109-source sample and to investigate the dependence of the mean unsigned surface magnetic-field strength on stellar mass, rotation, age, and convective-envelope structure.

\scriptsize
\begin{longtable}{lccccc}
\caption{\textbf{Sample Targets} \label{table:observing_table}} \\
\hline
 Object & Alternate Name & $\alpha$ & $\delta$ & K mag & UT Date \\
 \hline
 \endfirsthead
 
 \hline
 Object & Alt. Name & $\alpha$ & $\delta$ & K mag & iSHELL \\
 \hline
 \endhead




\hline
\multicolumn{6}{l}{\textit{$\beta$} Pic/ 32 Ori} \\
\hline
2MASS J16430128$-$1754274       &         &  16:43:01.3  &  $-$17:54:27    &   8.5  &  180723   \\ 
2MASS J19102820$-$2319486       &         &  19:10:28.2  &  $-$23:19:49    &   8.2  &  180807   \\ 
2MASS J20013718$-$3313139       &         &  20:01:37.2  &  $-$33:13:13    &   8.2  &  191015   \\ 
2MASS J20055640$-$3216591       &         &  20:05:56.4  &  $-$32:16:59    &   7.9  &  191015   \\ 
2MASS J21100535$-$1919573       &         &  21:10:05.4  &  $-$19:19:57    &   7.2  &  180628   \\ 
HIP 11437A            &     SE            &  02:27:29.2  &    +30:58:25    &   7.1  &  180807   \\ 
HIP 11437B            &     NW            &  02:27:29.2  &    +30:58:25    &   7.1  &  180807   \\ 
HIP 12545             &                   &  02:41:25.9  &    +05:59:18    &   7.1  &  180807   \\ 
TYC 112-1486-1        &                   & 05:20:31.8   &    +06:16:11    &   8.6  &  181010   \\
TYC 915-1391-1        &                   &  14 25 55.9  &    +14:12:10    &   7.3  &  190203   \\ 
                      &                   &              &                 &        &  \textbf{210129}    \\
TYC 6349-0200-1 NW    &    AZ Cap         &  20:56:02.7  &  $-$17:10:54    &   7.0  &  180807   \\ 
TYC 6349-0200-1 SE    &    AZ Cap         &  20:56:02.7  &  $-$17:10:54    &   7.0  &  180807   \\ 
TYC 6878-0195-1       &                   &  19:11:44.7  &  $-$26:04:09    &   7.4  &  180628   \\ 

\hline
\multicolumn{6}{l}{\textit{AB Doradus}} \\
\hline
HIP 113579             &                   &  23:00:19.4  &  $-$26:09:15    &   5.9  &  180628   \\ 
HIP 12635              &                   &  02:42:20.9  &    +38:37:21    &   7.8  &  180807   \\ 
HIP 16563 A            &     NW            &  03:33:13.5  &    +46:15:27    &   6.4  &  181005    \\ 
                       &                   &              &                 &        &  \textbf{180831}    \\
HIP 16563 B            &     SE            &  03:33:13.5  &    +46:15:27    &        &  181005   \\ 
                       &                   &              &                 &        &  \textbf{180831}    \\
HIP 17695              &                   &  03:47:23.3  &  $-$01:58:20    &   6.9  &  181005   \\ 
HIP 18859              &                   &  04:02:36.7  &  $-$00:16:08    &   4.2  &  181005   \\ 
HIP 81084              &                   &  16:33:41.6  &  $-$09:33:12    &   7.5  &  180723   \\ 
HIP 82688              &                   &  16:54:08.1  &  $-$04:20:25    &   6.4  &  180723   \\ 
HIP 110526 E           &                   &  22:23:29.1  &    +32:27:34    &   6.1  &  180724   \\ 
HIP 110526 W           &                   &  22:23:29.1  &    +32:27:34    &        &  180724   \\ 

\hline
\multicolumn{6}{l}{\textit{Pleiades}} \\
\hline
EPIC 211002011         &                   &  03:33:13.9  &    +23:00:23    &   9.7  &  181113   \\  
EPIC 211068400         &                   &  03:53:23.7  &    +24:03:54    &   9.4  &  181018   \\ 
EPIC 211095259         &                   &  03:40:30.7  &    +24:29:14    &   9.6  &  181018   \\  
\hline
\multicolumn{6}{l}{\textit{TW Hydrae Association}} \\
\hline
TWA 1                 &  TW Hya           &   11:01:51.9 & $-$34:42:17     &   7.3  &  181231   \\ 
TWA 3 B               &                   &  11:10:27.8  &  $-$37:31:53    &        &  190101   \\ 
TWA 4                 &                   &  11:22:05.3  & $-$24:46:39     &   5.6  &  210129   \\ 
TWA 6                 &                   &  10:18:28.7  &  $-$31:50:03    &   8.0  &  181231   \\ 
TWA 7                 &                   &  10:42:30.1  &  $-$33:40:16    &   6.9  &  191218   \\ 
TWA 8A                &                   &  11:32:41.3  &  $-$26:51:56    &   7.4  &  190101   \\ 
TWA 9A                &                   &  11:48:24.2  &  $-$37:28:49    &   7.8  &  190203   \\ 
TWA 9B                &                   &  11:48:23.7  &  $-$37:28:49    &   9.2  &  190203   \\ 
TWA 13 N              &                   &  11:21:17.2  &  $-$34:46:45    &   7.5  &  190203   \\ 
TWA 13 S              &                   &  11:21:17.4  &  $-$34:46:50    &   7.5  &  190203   \\ 
TWA 23                &                   &  12:07:27.4  &  $-$32:47:00    &   7.8  &           \\ 

                                 &        &              &                 &        &  \textbf{200427}    \\



\end{longtable}
\normalsize

{\scriptsize
\setlength{\tabcolsep}{2pt}
\begin{longtable}{@{}lcccccccc@{}}
\caption{Stellar parameters derived from \textit{K}-band spectra.}
\label{table:Stellar_params_Class12}\\
\hline\hline
Name & $T_{\rm K-band}$ & log($g$) & $v\sin(i)$ & $\langle B \rangle$ & Mass & Age & Conv. Radius & Conv. Mass  \\
 & (K) & & (km s$^{-1}$) & (kG) & ($M_\odot$) & (Myr) & Depth & $M_{\rm conv}/M_\star$\\
\hline
\endfirsthead
\caption[]{Stellar parameters derived from \textit{K}-band spectra (continued).}\\
\hline\hline
Name & $T_{\rm K-band}$ & log($g$) & $v\sin(i)$ & $\langle B \rangle$ & Mass & Age & Conv. Radius & Conv. Mass  \\
 & (K) & & (km s$^{-1}$) & (kG) & ($M_\odot$) & (Myr) & Depth & $M_{\rm conv}/M_\star$\\
\hline
\endhead
\hline
\endfoot
\multicolumn{9}{c}{\textit{Class II sources (Taurus-Auriga \& Ophiuchus, 2022 ApJ, 925, 21)}} \\
\hline
AA Tau                  &  $3593^{+76}_{-61}$  &  $3.82^{+0.11}_{-0.08}$  &  $14.44^{+0.68}_{-0.85}$  &  $1.88^{+0.14}_{-0.18}$  &  $0.55^{+0.08}_{-0.06}$  &  $2.9^{+1.4}_{-0.7}$  &  $1.000^{+0.000}_{-0.000}$  &  $1.000^{+0.000}_{-0.000}$ \\
BP Tau                  &  $3703^{+35}_{-48}$  &  $4.26^{+0.07}_{-0.07}$  &  $9.94^{+0.99}_{-2.61}$  &  $2.38^{+0.14}_{-0.15}$  &  $0.74^{+0.03}_{-0.05}$  &  $12.7^{+4.4}_{-3.1}$  &  $0.591^{+0.097}_{-0.069}$  &  $0.668^{+0.156}_{-0.147}$ \\
CI Tau                  &  $3888^{+73}_{-57}$  &  $3.74^{+0.14}_{-0.10}$  &  $12.71^{+0.48}_{-0.40}$  &  $1.78^{+0.12}_{-0.11}$  &  $0.83^{+0.12}_{-0.09}$  &  $1.8^{+1.2}_{-0.6}$  &  $1.000^{+0.000}_{-0.206}$  &  $1.000^{+0.000}_{-0.060}$ \\
CX Tau                  &  $3498^{+53}_{-47}$  &  $3.64^{+0.12}_{-0.10}$  &  $21.41^{+0.34}_{-0.32}$  &  $1.10^{+0.16}_{-0.16}$  &  $0.45^{+0.06}_{-0.05}$  &  $1.9^{+0.8}_{-0.5}$  &  $1.000^{+0.000}_{-0.000}$  &  $1.000^{+0.000}_{-0.000}$ \\
CY Tau                  &  $3403^{+21}_{-43}$  &  $3.82^{+0.06}_{-0.06}$  &  $10.55^{+0.33}_{-0.54}$  &  $1.39^{+0.09}_{-0.08}$  &  $0.41^{+0.02}_{-0.04}$  &  $3.3^{+0.8}_{-0.6}$  &  $1.000^{+0.000}_{-0.000}$  &  $1.000^{+0.000}_{-0.000}$ \\
DE Tau                  &  $3459^{+52}_{-40}$  &  $3.67^{+0.08}_{-0.07}$  &  $10.33^{+0.40}_{-0.33}$  &  $0.75^{+0.10}_{-0.10}$  &  $0.43^{+0.05}_{-0.04}$  &  $2.1^{+0.5}_{-0.4}$  &  $1.000^{+0.000}_{-0.000}$  &  $1.000^{+0.000}_{-0.000}$ \\
DK Tau A                &  $3501^{+29}_{-43}$  &  $3.71^{+0.09}_{-0.08}$  &  $17.40^{+0.72}_{-0.88}$  &  $2.33^{+0.16}_{-0.16}$  &  $0.46^{+0.03}_{-0.04}$  &  $2.2^{+0.8}_{-0.5}$  &  $1.000^{+0.000}_{-0.000}$  &  $1.000^{+0.000}_{-0.000}$ \\
DK Tau B                &  $3411^{+18}_{-67}$  &  $3.75^{+0.06}_{-0.06}$  &  $9.47^{+0.68}_{-0.34}$  &  $0.81^{+0.12}_{-0.12}$  &  $0.40^{+0.03}_{-0.04}$  &  $2.7^{+0.7}_{-0.5}$  &  $1.000^{+0.000}_{-0.000}$  &  $1.000^{+0.000}_{-0.000}$ \\
DL Tau                  &  $3915^{+41}_{-39}$  &  $3.81^{+0.07}_{-0.07}$  &  $9.77^{+0.37}_{-0.66}$  &  $2.05^{+0.09}_{-0.07}$  &  $0.88^{+0.07}_{-0.06}$  &  $2.3^{+0.7}_{-0.5}$  &  $1.000^{+0.000}_{-0.201}$  &  $1.000^{+0.000}_{-0.057}$ \\
DM Tau                  &  $3302^{+14}_{-23}$  &  $3.90^{+0.03}_{-0.02}$  &  $5.15^{+1.28}_{-0.07}$  &  $1.71^{+0.08}_{-0.06}$  &  $0.32^{+0.01}_{-0.02}$  &  $4.6^{+0.5}_{-0.3}$  &  $1.000^{+0.000}_{-0.000}$  &  $1.000^{+0.000}_{-0.000}$ \\
DN Tau                  &  $3520^{+27}_{-44}$  &  $3.65^{+0.06}_{-0.07}$  &  $11.01^{+0.21}_{-0.21}$  &  $1.59^{+0.06}_{-0.05}$  &  $0.47^{+0.03}_{-0.04}$  &  $1.9^{+0.4}_{-0.4}$  &  $1.000^{+0.000}_{-0.000}$  &  $1.000^{+0.000}_{-0.000}$ \\
DoAr 25                 &  $3696^{+56}_{-58}$  &  $3.52^{+0.10}_{-0.13}$  &  $15.90^{+0.34}_{-0.60}$  &  $2.09^{+0.12}_{-0.13}$  &  $0.60^{+0.06}_{-0.07}$  &  $1.1^{+0.4}_{-0.3}$  &  $1.000^{+0.000}_{-0.000}$  &  $1.000^{+0.000}_{-0.000}$ \\
DoAr 33                 &  $3697^{+35}_{-22}$  &  $3.86^{+0.05}_{-0.04}$  &  $12.68^{+0.33}_{-0.35}$  &  $2.16^{+0.06}_{-0.07}$  &  $0.64^{+0.04}_{-0.03}$  &  $3.1^{+0.6}_{-0.4}$  &  $1.000^{+0.000}_{-0.000}$  &  $1.000^{+0.000}_{-0.000}$ \\
DoAr 43 SW              &  $4221^{+56}_{-67}$  &  $3.65^{+0.20}_{-0.13}$  &  $34.57^{+2.06}_{-1.13}$  &  $2.04^{+0.47}_{-0.39}$  &  $1.13^{+0.15}_{-0.13}$  &  $1.1^{+1.2}_{-0.4}$  &  $1.000^{+0.000}_{-0.341}$  &  $1.000^{+0.000}_{-0.202}$ \\
DS Tau                  &  $3744^{+67}_{-66}$  &  $3.81^{+0.11}_{-0.10}$  &  $14.07^{+0.42}_{-0.43}$  &  $2.23^{+0.11}_{-0.13}$  &  $0.68^{+0.11}_{-0.08}$  &  $2.5^{+1.2}_{-0.8}$  &  $1.000^{+0.000}_{-0.078}$  &  $1.000^{+0.000}_{-0.011}$ \\
FM Tau                  &  $3378^{+88}_{-68}$  &  $3.88^{+0.08}_{-0.06}$  &  $10.25^{+1.20}_{-0.74}$  &  $2.86^{+0.18}_{-0.18}$  &  $0.39^{+\gtrsim0.08}_{-0.06}$  &  $4.0^{+1.4}_{-\gtrsim0.8}$  &  $1.000^{+0.000}_{-0.000}$  &  $1.000^{+0.000}_{-0.000}$ \\
FP Tau                  &  $3395^{+63}_{-82}$  &  $3.40^{+0.12}_{-0.20}$  &  $33.47^{+0.62}_{-0.65}$  &  $1.14^{+0.21}_{-0.25}$  &  $0.35^{+0.05}_{-0.06}$  &  $1.3^{+0.5}_{-0.4}$  &  $1.000^{+0.000}_{-0.000}$  &  $1.000^{+0.000}_{-0.000}$ \\
FX Tau A                &  $3552^{+53}_{-51}$  &  $3.81^{+0.08}_{-0.07}$  &  $5.62^{+0.19}_{-0.34}$  &  $0.99^{+0.07}_{-0.07}$  &  $0.52^{+0.06}_{-0.05}$  &  $2.9^{+0.9}_{-0.6}$  &  $1.000^{+0.000}_{-0.000}$  &  $1.000^{+0.000}_{-0.000}$ \\
GK Tau A                &  $3655^{+59}_{-57}$  &  $3.61^{+0.11}_{-0.12}$  &  $20.35^{+0.54}_{-0.55}$  &  $2.23^{+0.13}_{-0.13}$  &  $0.57^{+0.07}_{-0.06}$  &  $1.5^{+0.6}_{-0.5}$  &  $1.000^{+0.000}_{-0.000}$  &  $1.000^{+0.000}_{-0.000}$ \\
GM Aur                  &  $3843^{+57}_{-43}$  &  $3.91^{+0.08}_{-0.06}$  &  $14.06^{+0.52}_{-0.34}$  &  $1.99^{+0.12}_{-0.10}$  &  $0.83^{+0.09}_{-0.07}$  &  $3.3^{+1.2}_{-0.7}$  &  $0.882^{+0.118}_{-0.172}$  &  $0.980^{+0.020}_{-0.128}$ \\
GO Tau                  &  $3429^{+31}_{-48}$  &  $3.86^{+0.05}_{-0.05}$  &  $13.44^{+0.28}_{-0.48}$  &  $1.48^{+0.11}_{-0.09}$  &  $0.43^{+0.04}_{-0.04}$  &  $3.7^{+0.8}_{-0.5}$  &  $1.000^{+0.000}_{-0.000}$  &  $1.000^{+0.000}_{-0.000}$ \\
GSS 26                  &  $3498^{+83}_{-87}$  &  $3.44^{+0.10}_{-0.24}$  &  $17.94^{+0.71}_{-0.53}$  &  $2.57^{+0.17}_{-0.16}$  &  $0.42^{+0.08}_{-0.08}$  &  $1.2^{+0.4}_{-0.5}$  &  $1.000^{+0.000}_{-0.000}$  &  $1.000^{+0.000}_{-0.000}$ \\
GSS 37 W                &  $3590^{+47}_{-31}$  &  $3.45^{+0.06}_{-0.12}$  &  $16.73^{+0.45}_{-0.43}$  &  $1.87^{+0.10}_{-0.10}$  &  $0.50^{+0.05}_{-0.04}$  &  $1.1^{+0.2}_{-0.3}$  &  $1.000^{+0.000}_{-0.000}$  &  $1.000^{+0.000}_{-0.000}$ \\
GSS 39                  &  $3396^{+83}_{-63}$  &  $3.20^{+0.16}_{-0.10}$  &  $26.28^{+0.63}_{-0.75}$  &  $1.85^{+0.19}_{-0.18}$  &  $0.34^{+0.07}_{-0.04}$  &  $1.0^{+0.4}_{-0.7}$  &  $1.000^{+0.000}_{-0.000}$  &  $1.000^{+0.000}_{-0.000}$ \\
Haro 1-16               &  $3953^{+118}_{-109}$  &  $3.93^{+0.14}_{-0.09}$  &  $16.17^{+1.01}_{-1.14}$  &  $2.47^{+0.27}_{-0.26}$  &  $0.96^{+0.16}_{-0.15}$  &  $3.4^{+2.5}_{-1.1}$  &  $0.739^{+0.261}_{-0.184}$  &  $0.888^{+0.112}_{-0.301}$ \\
Haro 6-33               &  $3622^{+51}_{-62}$  &  $3.69^{+0.14}_{-0.12}$  &  $23.70^{+0.36}_{-0.63}$  &  $1.35^{+0.24}_{-0.19}$  &  $0.55^{+0.06}_{-0.06}$  &  $1.9^{+1.1}_{-0.6}$  &  $1.000^{+0.000}_{-0.000}$  &  $1.000^{+0.000}_{-0.000}$ \\
HK Tau A                &  $3509^{+46}_{-48}$  &  $3.62^{+0.10}_{-0.09}$  &  $22.39^{+0.26}_{-0.47}$  &  $1.15^{+0.14}_{-0.14}$  &  $0.46^{+0.05}_{-0.04}$  &  $1.8^{+0.6}_{-0.4}$  &  $1.000^{+0.000}_{-0.000}$  &  $1.000^{+0.000}_{-0.000}$ \\
HO Tau                  &  $3427^{+45}_{-50}$  &  $4.34^{+0.09}_{-0.07}$  &  $22.66^{+0.61}_{-0.72}$  &  $0.93^{+0.29}_{-0.30}$  &  $0.44^{+0.05}_{-0.05}$  &  $17.9^{+6.7}_{-4.0}$  &  $0.814^{+0.186}_{-0.155}$  &  $0.956^{+0.044}_{-0.161}$ \\
HP Tau                  &  $4119^{+39}_{-39}$  &  $3.81^{+0.11}_{-0.09}$  &  $17.27^{+0.51}_{-0.70}$  &  $2.13^{+0.14}_{-0.12}$  &  $1.10^{+0.09}_{-0.08}$  &  $2.0^{+1.0}_{-0.6}$  &  $0.775^{+0.225}_{-0.137}$  &  $0.932^{+0.068}_{-0.173}$ \\
IP Tau                  &  $3659^{+41}_{-37}$  &  $4.34^{+0.05}_{-0.05}$  &  $12.67^{+1.23}_{-0.39}$  &  $2.64^{+0.11}_{-0.11}$  &  $0.69^{+0.04}_{-0.04}$  &  $17.4^{+4.5}_{-3.3}$  &  $0.560^{+0.061}_{-0.056}$  &  $0.606^{+0.118}_{-0.125}$ \\
IQ Tau                  &  $3549^{+54}_{-60}$  &  $3.60^{+0.13}_{-0.12}$  &  $15.59^{+0.39}_{-0.33}$  &  $1.85^{+0.11}_{-0.11}$  &  $0.48^{+0.06}_{-0.06}$  &  $1.6^{+0.8}_{-0.5}$  &  $1.000^{+0.000}_{-0.000}$  &  $1.000^{+0.000}_{-0.000}$ \\
LkCa 15                 &  $4093^{+45}_{-41}$  &  $4.16^{+0.19}_{-0.08}$  &  $15.15^{+0.89}_{-0.49}$  &  $1.97^{+0.13}_{-0.13}$  &  $1.10^{+0.07}_{-0.20}$  &  $8.5^{+16.1}_{-2.7}$  &  $0.487^{+0.068}_{-0.094}$  &  $0.429^{+0.158}_{-0.239}$ \\
ROX 25                  &  $4400^{+51}_{-46}$  &  $3.95^{+0.13}_{-0.22}$  &  $28.81^{+0.57}_{-0.60}$  &  $0.71^{+0.61}_{-0.57}$  &  $1.42^{+0.06}_{-0.11}$  &  $3.2^{+2.8}_{-1.8}$  &  $0.542^{+0.199}_{-0.089}$  &  $0.570^{+0.346}_{-0.224}$ \\
ROX 27                  &  $3760^{+58}_{-51}$  &  $3.60^{+0.13}_{-0.11}$  &  $18.21^{+0.41}_{-0.44}$  &  $1.83^{+0.13}_{-0.11}$  &  $0.66^{+0.09}_{-0.06}$  &  $1.3^{+0.7}_{-0.4}$  &  $1.000^{+0.000}_{-0.000}$  &  $1.000^{+0.000}_{-0.000}$ \\
UY Aur NE               &  $3603^{+64}_{-45}$  &  $3.42^{+0.10}_{-0.08}$  &  $21.03^{+0.48}_{-0.40}$  &  $1.75^{+0.13}_{-0.12}$  &  $0.50^{+0.06}_{-0.04}$  &  $1.0^{+0.3}_{-0.2}$  &  $1.000^{+0.000}_{-0.000}$  &  $1.000^{+0.000}_{-0.000}$ \\
V710 Tau N              &  $3484^{+35}_{-20}$  &  $3.76^{+0.05}_{-0.04}$  &  $17.96^{+0.44}_{-0.34}$  &  $1.83^{+0.09}_{-0.09}$  &  $0.46^{+0.03}_{-0.04}$  &  $2.6^{+0.5}_{-0.4}$  &  $1.000^{+0.000}_{-0.000}$  &  $1.000^{+0.000}_{-0.000}$ \\
V710 Tau S              &  $3400^{+7}_{-10}$  &  $3.78^{+0.03}_{-0.03}$  &  $25.12^{+0.22}_{-0.30}$  &  $0.88^{+0.14}_{-0.17}$  &  $0.40^{+0.02}_{-0.02}$  &  $3.0^{+0.3}_{-0.3}$  &  $1.000^{+0.000}_{-0.000}$  &  $1.000^{+0.000}_{-0.000}$ \\
WSB 82                  &  $3968^{+169}_{-142}$  &  $3.99^{+0.44}_{-0.22}$  &  $32.03^{+0.96}_{-0.83}$  &  $3.24^{+0.75}_{-0.63}$  &  $1.00^{+0.18}_{-0.23}$  &  $4.2^{+34.7}_{-2.4}$  &  $0.668^{+0.332}_{-0.295}$  &  $0.797^{+0.203}_{-0.656}$ \\
YLW 58                  &  $3004^{+37}_{-110}$  &  $3.10^{+0.10}_{-0.37}$  &  $12.14^{+1.20}_{-1.00}$  &  $1.18^{+0.20}_{-0.15}$  &  $0.15^{+\gtrsim0.02}_{-\gtrsim0.05}$  &  $0.2^{+0.1}_{-\gtrsim0.1}$  &  $1.000^{+0.000}_{-0.000}$  &  $1.000^{+0.000}_{-0.000}$ \\
\hline
\multicolumn{9}{c}{\textit{Class I \& Flat-Spectrum sources (2024 ApJ, 972, 149 and 2020 ApJ, 898, 109)}} \\
\hline
DG Tau                  &  $4035^{+58}_{-70}$  &  $3.28^{+0.13}_{-0.20}$  &  $27.31^{+1.20}_{-1.34}$  &  $1.52^{+0.33}_{-0.34}$  &  $0.80^{+0.11}_{-0.18}$  &  $0.5^{+0.2}_{-0.1}$  &  $1.000^{+0.000}_{-0.000}$  &  $1.000^{+0.000}_{-0.000}$ \\
{[EC92]} 92             &  $3747^{+72}_{-78}$  &  $2.89^{+0.12}_{-0.11}$  &  $46.71^{+1.04}_{-1.25}$  &  $2.60^{+0.34}_{-0.35}$  &  $<0.50$  &  $<0.1$  &  $\sim1.000$  &  $\sim1.000$ \\
{[EC92]} 95             &  $4207^{+116}_{-72}$  &  $3.85^{+0.11}_{-0.19}$  &  $63.15^{+1.96}_{-2.33}$  &  $4.13^{+0.56}_{-4.13}$  &  $1.22^{+0.13}_{-0.17}$  &  $2.2^{+1.2}_{-1.1}$  &  $0.681^{+0.319}_{-0.124}$  &  $0.833^{+0.167}_{-0.233}$ \\
Elias 2-32              &  $3387^{+52}_{-59}$  &  $2.79^{+0.10}_{-0.12}$  &  $25.38^{+0.41}_{-0.42}$  &  $1.22^{+0.14}_{-0.15}$  &  out of grid  &  out of grid  &  out of grid  &  out of grid \\
GV Tau S                &  $3812^{+66}_{-74}$  &  $3.26^{+0.12}_{-0.17}$  &  $26.38^{+0.77}_{-0.99}$  &  $1.15^{+0.32}_{-0.35}$  &  $0.64^{+0.08}_{-0.12}$  &  $0.5^{+0.2}_{-0.1}$  &  $1.000^{+0.000}_{-0.000}$  &  $1.000^{+0.000}_{-0.000}$ \\
{[GY92]} 235            &  $3374^{+88}_{-162}$  &  $3.63^{+0.17}_{-0.34}$  &  $12.05^{+0.80}_{-0.94}$  &  $<0.94$  &  $0.37^{+0.08}_{-0.12}$  &  $2.1^{+1.7}_{-1.0}$  &  $1.000^{+0.000}_{-0.000}$  &  $1.000^{+0.000}_{-0.000}$ \\
{[GY92]} 284            &  $3390^{+64}_{-65}$  &  $3.81^{+0.09}_{-0.11}$  &  $5.94^{+0.58}_{-0.36}$  &  $1.17^{+0.10}_{-0.11}$  &  $0.39^{+0.06}_{-0.06}$  &  $3.3^{+1.2}_{-1.0}$  &  $1.000^{+0.000}_{-0.000}$  &  $1.000^{+0.000}_{-0.000}$ \\
{[GY92]} 33             &  $3755^{+50}_{-62}$  &  $3.91^{+0.07}_{-0.09}$  &  $13.07^{+0.94}_{-0.37}$  &  $2.16^{+0.12}_{-0.11}$  &  $0.70^{+0.10}_{-0.07}$  &  $3.5^{+1.0}_{-1.0}$  &  $1.000^{+0.000}_{-0.196}$  &  $1.000^{+0.000}_{-0.056}$ \\
Haro 6-13               &  $3694^{+102}_{-103}$  &  $3.52^{+0.23}_{-0.21}$  &  $22.20^{+0.83}_{-0.80}$  &  $1.16^{+0.30}_{-0.30}$  &  $0.59^{+0.14}_{-0.11}$  &  $1.1^{+1.2}_{-0.5}$  &  $1.000^{+0.000}_{-0.000}$  &  $1.000^{+0.000}_{-0.000}$ \\
Haro 6-28 A             &  $3287^{+31}_{-39}$  &  $3.86^{+0.05}_{-0.06}$  &  $12.98^{+0.33}_{-0.58}$  &  $1.18^{+0.15}_{-0.16}$  &  $0.31^{+0.03}_{-0.03}$  &  $4.1^{+0.8}_{-0.7}$  &  $1.000^{+0.000}_{-0.000}$  &  $1.000^{+0.000}_{-0.000}$ \\
IRAS 03260+3111(B)      &  $3200^{+90}_{-88}$  &  $3.16^{+0.16}_{-0.16}$  &  $23.31^{+1.36}_{-0.78}$  &  $<1.02$  &  $0.24^{+0.05}_{-\gtrsim0.04}$  &  $0.4^{+1.2}_{-\gtrsim0.3}$  &  $1.000^{+0.000}_{-0.000}$  &  $1.000^{+0.000}_{-0.000}$ \\
IRAS 03301+3111         &  $3457^{+73}_{-85}$  &  $3.32^{+0.13}_{-0.14}$  &  $10.22^{+0.81}_{-0.67}$  &  $1.66^{+0.11}_{-0.11}$  &  $0.39^{+0.07}_{-0.06}$  &  $1.1^{+0.4}_{-0.3}$  &  $1.000^{+0.000}_{-0.000}$  &  $1.000^{+0.000}_{-0.000}$ \\
IRAS 04108+2803(E)      &  $3779^{+65}_{-84}$  &  $3.71^{+0.13}_{-0.16}$  &  $17.35^{+0.90}_{-0.68}$  &  $2.14^{+0.17}_{-0.17}$  &  $0.70^{+0.10}_{-0.11}$  &  $1.8^{+1.1}_{-0.7}$  &  $1.000^{+0.000}_{-0.000}$  &  $1.000^{+0.000}_{-0.000}$ \\
IRAS 04113+2758(S)      &  $3204^{+41}_{-16}$  &  $3.14^{+0.06}_{-0.05}$  &  $26.31^{+0.20}_{-0.58}$  &  $1.86^{+0.10}_{-0.11}$  &  $0.24^{+0.02}_{-0.01}$  &  $0.3^{+0.7}_{-0.2}$  &  $1.000^{+0.000}_{-0.000}$  &  $1.000^{+0.000}_{-0.000}$ \\
IRAS 04181+2654(M)      &  $3520^{+68}_{-45}$  &  $3.71^{+0.11}_{-0.12}$  &  $36.94^{+0.72}_{-0.90}$  &  $<0.92$  &  $0.48^{+0.07}_{-0.05}$  &  $2.2^{+0.9}_{-0.7}$  &  $1.000^{+0.000}_{-0.000}$  &  $1.000^{+0.000}_{-0.000}$ \\
IRAS 04181+2654(S)      &  $3376^{+84}_{-128}$  &  $3.75^{+0.13}_{-0.36}$  &  $15.20^{+1.31}_{-1.36}$  &  $1.90^{+0.33}_{-0.38}$  &  $0.37^{+0.09}_{-0.10}$  &  $2.8^{+1.7}_{-1.6}$  &  $1.000^{+0.000}_{-0.000}$  &  $1.000^{+0.000}_{-0.000}$ \\
IRAS 04295+2251         &  $3429^{+136}_{-134}$  &  $3.41^{+0.33}_{-0.22}$  &  $50.60^{+3.28}_{-2.93}$  &  $3.56^{+0.79}_{-0.86}$  &  $0.37^{+0.14}_{-0.09}$  &  $1.3^{+1.7}_{-0.5}$  &  $1.000^{+0.000}_{-0.000}$  &  $1.000^{+0.000}_{-0.000}$ \\
IRAS 04489+3042         &  $3324^{+73}_{-210}$  &  $3.70^{+0.12}_{-0.47}$  &  $22.32^{+0.83}_{-0.74}$  &  $1.26^{+0.47}_{-0.34}$  &  $0.34^{+0.06}_{-0.15}$  &  $2.6^{+1.8}_{-1.7}$  &  $1.000^{+0.000}_{-0.000}$  &  $1.000^{+0.000}_{-0.000}$ \\
IRAS 04591-0856         &  $3339^{+129}_{-122}$  &  $3.26^{+0.18}_{-0.22}$  &  $24.60^{+1.66}_{-1.18}$  &  $<1.21$  &  $0.31^{+0.10}_{-0.07}$  &  $1.2^{+0.6}_{-1.0}$  &  $1.000^{+0.000}_{-0.000}$  &  $1.000^{+0.000}_{-0.000}$ \\
IRAS 05379-0758(2)      &  $3459^{+97}_{-94}$  &  $3.13^{+0.17}_{-0.12}$  &  $30.34^{+0.91}_{-0.95}$  &  $2.36^{+0.23}_{-0.27}$  &  $0.37^{+0.08}_{-0.06}$  &  $0.7^{+0.5}_{-0.6}$  &  $1.000^{+0.000}_{-0.000}$  &  $1.000^{+0.000}_{-0.000}$ \\
IRAS 05555-1405(4)      &  $3966^{+155}_{-164}$  &  $3.27^{+0.53}_{-0.27}$  &  $63.40^{+1.19}_{-1.06}$  &  $1.17^{+0.79}_{-1.13}$  &  $0.75^{+0.35}_{-0.24}$  &  $0.5^{+1.9}_{-0.3}$  &  $1.000^{+0.000}_{-0.214}$  &  $1.000^{+0.000}_{-0.058}$ \\
IRAS 16285-2358         &  $3318^{+93}_{-76}$  &  $3.77^{+0.14}_{-0.16}$  &  $17.25^{+0.73}_{-1.14}$  &  $1.71^{+0.26}_{-0.28}$  &  $0.34^{+0.09}_{-0.07}$  &  $3.1^{+1.8}_{-1.2}$  &  $1.000^{+0.000}_{-0.000}$  &  $1.000^{+0.000}_{-0.000}$ \\
IRAS 16288-2450(W2)     &  $3473^{+41}_{-70}$  &  $3.78^{+0.07}_{-0.10}$  &  $30.53^{+1.64}_{-1.59}$  &  $3.33^{+0.28}_{-0.28}$  &  $0.45^{+0.04}_{-0.06}$  &  $2.8^{+0.8}_{-0.8}$  &  $1.000^{+0.000}_{-0.000}$  &  $1.000^{+0.000}_{-0.000}$ \\
IRAS 19247+2238(1)      &  $3635^{+83}_{-71}$  &  $3.43^{+0.19}_{-0.11}$  &  $15.85^{+0.73}_{-0.86}$  &  $2.08^{+0.18}_{-0.19}$  &  $0.53^{+0.10}_{-0.07}$  &  $1.0^{+0.7}_{-0.3}$  &  $1.000^{+0.000}_{-0.000}$  &  $1.000^{+0.000}_{-0.000}$ \\
IRAS 19247+2238(2)      &  $3580^{+97}_{-95}$  &  $3.52^{+0.17}_{-0.11}$  &  $25.87^{+0.85}_{-1.16}$  &  $2.39^{+0.28}_{-0.29}$  &  $0.50^{+0.10}_{-0.08}$  &  $1.3^{+0.9}_{-0.4}$  &  $1.000^{+0.000}_{-0.000}$  &  $1.000^{+0.000}_{-0.000}$ \\
{[TS84]} IRS5 (NE)      &  $3295^{+89}_{-81}$  &  $3.08^{+0.16}_{-0.08}$  &  $40.55^{+0.81}_{-1.16}$  &  $2.01^{+0.36}_{-0.34}$  &  $0.28^{+0.06}_{-0.04}$  &  $0.2^{+1.1}_{-0.1}$  &  $1.000^{+0.000}_{-0.000}$  &  $1.000^{+0.000}_{-0.000}$ \\
EM* SR24A               &  $4010^{+122}_{-141}$  &  $3.57^{+0.32}_{-0.46}$  &  $35.14^{+1.61}_{-1.46}$  &  $<0.78$  &  $0.89^{+0.26}_{-0.30}$  &  $1.0^{+2.1}_{-0.6}$  &  $1.000^{+0.000}_{-0.320}$  &  $1.000^{+0.000}_{-0.179}$ \\
V347 Aur                &  $3190^{+105}_{-93}$  &  $2.94^{+0.25}_{-0.15}$  &  $12.01^{+0.61}_{-0.30}$  &  $1.27^{+0.16}_{-0.17}$  &  $<0.24$  &  $<0.1$  &  $\sim1.000$  &  $\sim1.000$ \\
VSSG 17                 &  $3290^{+87}_{-90}$  &  $2.94^{+0.21}_{-0.12}$  &  $45.45^{+0.63}_{-0.90}$  &  $2.13^{+0.44}_{-0.53}$  &  $<0.26$  &  $<0.1$  &  $\sim1.000$  &  $\sim1.000$ \\
WL20(E)                 &  $3621^{+78}_{-48}$  &  $3.65^{+0.12}_{-0.11}$  &  $42.82^{+1.59}_{-1.25}$  &  $2.65^{+0.29}_{-0.29}$  &  $0.54^{+0.09}_{-0.05}$  &  $1.7^{+0.8}_{-0.5}$  &  $1.000^{+0.000}_{-0.000}$  &  $1.000^{+0.000}_{-0.000}$ \\
WL20(W)                 &  $3390^{+53}_{-52}$  &  $3.80^{+0.10}_{-0.11}$  &  $34.14^{+0.53}_{-1.06}$  &  $1.47^{+0.42}_{-0.59}$  &  $0.39^{+0.05}_{-0.04}$  &  $3.2^{+1.3}_{-0.9}$  &  $1.000^{+0.000}_{-0.000}$  &  $1.000^{+0.000}_{-0.000}$ \\
WLY2-42                 &  $3308^{+67}_{-46}$  &  $3.45^{+0.17}_{-0.07}$  &  $22.04^{+1.01}_{-0.51}$  &  $2.27^{+0.12}_{-0.11}$  &  $0.31^{+0.06}_{-0.03}$  &  $1.6^{+0.7}_{-0.3}$  &  $1.000^{+0.000}_{-0.000}$  &  $1.000^{+0.000}_{-0.000}$ \\
T Tauri North & $3976^{+90}_{-90}$ & $3.45^{+0.14}_{-0.14}$ & $20.8^{+0.17}_{-0.13}$ & $1.99^{+0.04}_{-0.05}$ & $0.82^{+0.11}_{-0.12}$ & $0.71^{+0.2}_{-0.4}$ &  $1.000^{+0.000}_{-0.000}$ &  $1.000^{+0.000}_{-0.000}$ \\ 
\hline
\end{longtable}

\noindent\textit{Notes.}
Stellar parameters derived from \textit{K}-band iSHELL spectroscopy using the magnetic radiative transfer code MoogStokes.
Class I/flat spectrum source parameters are from \citet{Flores2024} and \citet{Flores2020};  
Class II source parameters are from \citet{Flores2022}; 
Class III source parameters are from this paper.; 
Uncertainties are $3\sigma$ deviations from MCMC distributions.
Upper limits on $\langle B \rangle$ correspond to the best-fitting magnetic models, but are reported as upper limits because their visual improvement over the non-magnetic models is only marginal.
Mass, ages, convective radius and convective mass  were derived from comparing the T$_{K-band}$ and log(g) to the updated Feiden models.
}

{\scriptsize
\setlength{\tabcolsep}{2pt}
\begin{longtable}{@{}lcccccccc@{}}
\caption{Class III stellar parameters derived from \textit{K}-band spectra.}
\label{table:Stellar_params_Class3}\\
\hline\hline
Name & $T_{\rm K-band}$ & log($g$) & $v\sin(i)$ & $\langle B \rangle$ & Mass & Age & Conv. Radius & Conv. Mass  \\
 & (K) & & (km s$^{-1}$) & (kG) & ($M_\odot$) & (Myr) & Depth & $M_{\rm conv}/M_\star$\\
\hline
\endfirsthead
\caption[]{Class III stellar parameters derived from \textit{K}-band spectra (continued).}\\
\hline\hline
Name & $T_{\rm K-band}$ & log($g$) & $v\sin(i)$ & $\langle B \rangle$ & Mass & Age & Conv. Radius & Conv. Mass  \\
 & (K) & & (km s$^{-1}$) & (kG) & ($M_\odot$) & (Myr) & Depth & $M_{\rm conv}/M_\star$\\
\hline
\endhead
\hline
\endfoot
\hline
\multicolumn{9}{c}{\textit{TW Hydrae Association (7-13 Myr)}} \\
\hline
TWA 1  &  $3681^{+60}_{-58}$  &  $4.61^{+0.12}_{-0.12}$  &  $8.40$  &  $2.60^{+0.13}_{-0.13}$  &  $0.71^{+0.06}_{-0.08}$  &  $10.0^{+3.0}_{-3.0}$  &  $0.659^{+0.181}_{-0.090}$  &  $0.784^{+0.177}_{-0.160}$ \\
TWA 13N  &  $3671^{+35}_{-38}$  &  $4.15^{+0.07}_{-0.07}$  &  $12.59^{+0.47}_{-0.47}$  &  $2.08^{+0.08}_{-0.08}$  &  $0.70^{+0.04}_{-0.06}$  &  $10.0^{+3.0}_{-3.0}$  &  $0.665^{+0.164}_{-0.081}$  &  $0.795^{+0.161}_{-0.140}$ \\
TWA 13S  &  $3652^{+35}_{-34}$  &  $4.08^{+0.07}_{-0.07}$  &  $12.43^{+0.44}_{-0.47}$  &  $1.69^{+0.08}_{-0.08}$  &  $0.68^{+0.04}_{-0.05}$  &  $10.0^{+3.0}_{-3.0}$  &  $0.681^{+0.165}_{-0.085}$  &  $0.815^{+0.148}_{-0.140}$ \\
TWA 23  &  $3481^{+66}_{-70}$  &  $4.33^{+0.13}_{-0.13}$  &  $16.86^{+0.72}_{-0.77}$  &  $1.32^{+0.26}_{-0.30}$  &  $0.49^{+0.08}_{-0.08}$  &  $10.0^{+3.0}_{-3.0}$  &  $0.965^{+0.035}_{-0.246}$  &  $1.000^{+0.000}_{-0.131}$ \\
TWA 3B  &  $3456^{+74}_{-76}$  &  $4.38^{+0.12}_{-0.11}$  &  $15.68^{+0.77}_{-0.80}$  &  $1.64^{+0.19}_{-0.20}$  &  $0.47^{+0.09}_{-0.08}$  &  $10.0^{+3.0}_{-3.0}$  &  $1.000^{+0.000}_{-0.258}$  &  $1.000^{+0.000}_{-0.105}$ \\
TWA 4  &  $3949^{+24}_{-27}$  &  $4.10^{+0.04}_{-0.04}$  &  $8.55^{+0.39}_{-0.37}$  &  $0.87^{+0.07}_{-0.07}$  &  $0.97^{+0.04}_{-0.05}$  &  $10.0^{+3.0}_{-3.0}$  &  $0.514^{+0.069}_{-0.039}$  &  $0.496^{+0.149}_{-0.096}$ \\
TWA 6A  &  $3919^{+13}_{-14}$  &  $4.29^{+0.03}_{-0.02}$  &  $77.90^{+0.28}_{-0.37}$  &  $2.22^{+0.24}_{-0.15}$  &  $0.95^{+0.03}_{-0.03}$  &  $10.0^{+3.0}_{-3.0}$  &  $0.526^{+0.066}_{-0.039}$  &  $0.524^{+0.139}_{-0.092}$ \\
TWA 7  &  $3596^{+71}_{-68}$  &  $4.81^{+0.11}_{-0.12}$  &  $2.10^{+0.52}_{-0.10}$  &  $2.25^{+0.11}_{-0.11}$  &  $0.63^{+0.08}_{-0.08}$  &  $10.0^{+3.0}_{-3.0}$  &  $0.736^{+0.264}_{-0.128}$  &  $0.884^{+0.116}_{-0.184}$ \\
TWA 8A  &  $3688^{+62}_{-75}$  &  $5.05^{+0.05}_{-0.13}$  &  $2.20^{+0.77}_{-0.20}$  &  $2.76^{+0.16}_{-0.16}$  &  $0.72^{+0.07}_{-0.12}$  &  $10.0^{+3.0}_{-3.0}$  &  $0.654^{+0.275}_{-0.089}$  &  $0.777^{+0.212}_{-0.159}$ \\
TWA 9A  &  $3866^{+36}_{-36}$  &  $4.18^{+0.07}_{-0.07}$  &  $11.25^{+0.44}_{-0.42}$  &  $2.14^{+0.07}_{-0.07}$  &  $0.90^{+0.04}_{-0.04}$  &  $10.0^{+3.0}_{-3.0}$  &  $0.549^{+0.091}_{-0.052}$  &  $0.576^{+0.175}_{-0.119}$ \\
TWA 9B  &  $3550^{+62}_{-58}$  &  $4.44^{+0.10}_{-0.10}$  &  $8.52^{+0.73}_{-0.67}$  &  $1.63^{+0.10}_{-0.10}$  &  $0.57^{+0.08}_{-0.07}$  &  $10.0^{+3.0}_{-3.0}$  &  $0.798^{+0.202}_{-0.148}$  &  $0.940^{+0.060}_{-0.168}$ \\
\hline
\multicolumn{9}{c}{\textit{$\beta$ Pictoris Moving Group / 32 Ori (20-25 Myr)}} \\
\hline
TYC 112-1486-1  &  $4089^{+38}_{-38}$  &  $4.40^{+0.07}_{-0.07}$  &  $14.78^{+0.52}_{-0.49}$  &  $2.16^{+0.12}_{-0.12}$  &  $0.91^{+0.05}_{-0.04}$  &  $22.5^{+2.5}_{-2.5}$  &  $0.406^{+0.014}_{-0.012}$  &  $0.224^{+0.035}_{-0.031}$ \\
HIP 11437 NW  &  $3812^{+35}_{-37}$  &  $5.10^{+0.00}_{-0.04}$  &  $6.81^{+0.66}_{-0.68}$  &  $2.80^{+0.12}_{-0.12}$  &  $0.80^{+0.03}_{-0.04}$  &  $22.5^{+2.5}_{-2.5}$  &  $0.457^{+0.028}_{-0.016}$  &  $0.364^{+0.071}_{-0.041}$ \\
HIP 11437 SE  &  $4147^{+24}_{-26}$  &  $4.45^{+0.05}_{-0.05}$  &  $2.01^{+0.10}_{-0.01}$  &  $1.53^{+0.04}_{-0.04}$  &  $0.94^{+0.03}_{-0.04}$  &  $22.5^{+2.5}_{-2.5}$  &  $0.394^{+0.010}_{-0.008}$  &  $0.191^{+0.030}_{-0.025}$ \\
TYC 6349-0200-1 NW  &  $4028^{+32}_{-33}$  &  $4.32^{+0.06}_{-0.06}$  &  $15.64^{+0.48}_{-0.48}$  &  $1.61^{+0.12}_{-0.12}$  &  $0.89^{+0.04}_{-0.03}$  &  $22.5^{+2.5}_{-2.5}$  &  $0.416^{+0.014}_{-0.012}$  &  $0.250^{+0.037}_{-0.032}$ \\
TYC 6349-0200-1 SE  &  $3411^{+95}_{-88}$  &  $4.47^{+0.17}_{-0.17}$  &  $23.23^{+1.04}_{-1.00}$  &  $1.84^{+0.36}_{-0.39}$  &  $0.43^{+0.10}_{-0.09}$  &  $22.5^{+2.5}_{-2.5}$  &  $0.764^{+0.236}_{-0.145}$  &  $0.921^{+0.079}_{-0.192}$ \\
TYC 6878-0195-1  &  $4212^{+28}_{-28}$  &  $4.47^{+0.05}_{-0.05}$  &  $9.59^{+0.45}_{-0.47}$  &  $1.23^{+0.08}_{-0.09}$  &  $0.95^{+0.04}_{-0.03}$  &  $22.5^{+2.5}_{-2.5}$  &  $0.390^{+0.008}_{-0.008}$  &  $0.181^{+0.021}_{-0.022}$ \\
2MASS J19102820-2319486  &  $3640^{+66}_{-69}$  &  $4.94^{+0.12}_{-0.12}$  &  $16.18^{+0.84}_{-0.87}$  &  $2.45^{+0.19}_{-0.22}$  &  $0.66^{+0.06}_{-0.07}$  &  $22.5^{+2.5}_{-2.5}$  &  $0.532^{+0.069}_{-0.047}$  &  $0.550^{+0.142}_{-0.112}$ \\
2MASS J20013718-3313139  &  $3644^{+48}_{-48}$  &  $4.54^{+0.09}_{-0.09}$  &  $2.05^{+0.32}_{-0.05}$  &  $1.70^{+0.08}_{-0.07}$  &  $0.67^{+0.05}_{-0.05}$  &  $22.5^{+2.5}_{-2.5}$  &  $0.530^{+0.051}_{-0.038}$  &  $0.545^{+0.108}_{-0.091}$ \\
2MASS J20055640-3216591  &  $3682^{+41}_{-42}$  &  $4.60^{+0.08}_{-0.08}$  &  $5.63^{+0.57}_{-0.55}$  &  $1.94^{+0.08}_{-0.08}$  &  $0.70^{+0.04}_{-0.04}$  &  $22.5^{+2.5}_{-2.5}$  &  $0.510^{+0.040}_{-0.031}$  &  $0.496^{+0.091}_{-0.075}$ \\
2MASS J21100535-1919573  &  $3442^{+48}_{-45}$  &  $4.57^{+0.09}_{-0.09}$  &  $10.74^{+0.59}_{-0.58}$  &  $2.24^{+0.12}_{-0.11}$  &  $0.46^{+0.05}_{-0.05}$  &  $22.5^{+2.5}_{-2.5}$  &  $0.716^{+0.134}_{-0.080}$  &  $0.872^{+0.097}_{-0.115}$ \\
\hline
\multicolumn{9}{c}{\textit{Pleiades (100-125 Myr)}} \\
\hline
EPIC 211068400  &  $5244^{+84}_{-81}$  &  $4.50^{+0.13}_{-0.14}$  &  $13.70$  &  $0.11^{+0.26}_{-0.11}$  &  $0.96^{+0.02}_{-0.02}$  &  $112.5^{+12.5}_{-12.5}$  &  $0.259^{+0.006}_{-0.006}$  &  $0.021^{+0.003}_{-0.002}$ \\
EPIC 211002011  &  $4933^{+55}_{-72}$  &  $5.07^{+0.03}_{-0.09}$  &  $5.76^{+0.77}_{-0.81}$  &  $0.15^{+0.27}_{-0.15}$  &  $0.88^{+0.01}_{-0.02}$  &  $112.5^{+12.5}_{-12.5}$  &  $0.279^{+0.004}_{-0.003}$  &  $0.032^{+0.003}_{-0.002}$ \\
EPIC 211095259  &  $4947^{+64}_{-62}$  &  $4.81^{+0.08}_{-0.08}$  &  $6.60$  &  $0.08^{+0.23}_{-0.08}$  &  $0.88^{+0.02}_{-0.02}$  &  $112.5^{+12.5}_{-12.5}$  &  $0.278^{+0.003}_{-0.004}$  &  $0.032^{+0.002}_{-0.002}$ \\
\hline
\multicolumn{9}{c}{\textit{AB Doradus Moving Group ($\sim$130 Myr)}} \\
\hline
HIP 110526 E  &  $3627^{+64}_{-62}$  &  $4.97^{+0.12}_{-0.13}$  &  $22.33^{+2.01}_{-2.09}$  &  $2.68^{+0.25}_{-0.28}$  &  $0.50^{+0.02}_{-0.02}$  &  $130.0$  &  $0.381^{+0.015}_{-0.014}$  &  $0.201^{+0.042}_{-0.033}$ \\
HIP 110526 W  &  $3714^{+33}_{-45}$  &  $5.07^{+0.03}_{-0.08}$  &  $21.86^{+1.35}_{-1.28}$  &  $2.51^{+0.19}_{-0.22}$  &  $0.53^{+0.01}_{-0.02}$  &  $130.0$  &  $0.362^{+0.010}_{-0.007}$  &  $0.158^{+0.021}_{-0.014}$ \\
HIP 113579  &  $6515^{+758}_{-290}$  &  $3.93^{+0.42}_{-0.72}$  &  $11.74^{+0.28}_{-0.26}$  &  $0.12^{+0.39}_{-0.12}$  &  $1.29^{+0.22}_{-0.08}$  &  $130.0$  &  $0.118^{+0.038}_{-0.013}$  &  $0.000^{+0.001}_{-0.000}$ \\
HIP 12635  &  $4604^{+50}_{-48}$  &  $4.77^{+0.09}_{-0.09}$  &  $11.11^{+0.74}_{-0.81}$  &  $0.01^{+0.06}_{-0.01}$  &  $0.80^{+0.01}_{-0.01}$  &  $130.0$  &  $0.294^{+0.002}_{-0.002}$  &  $0.045^{+0.002}_{-0.002}$ \\
HIP 16563 NW  &  $4918^{+89}_{-85}$  &  $4.68^{+0.13}_{-0.14}$  &  $17.42^{+0.76}_{-0.82}$  &  $0.05^{+0.24}_{-0.05}$  &  $0.87^{+0.02}_{-0.02}$  &  $130.0$  &  $0.280^{+0.004}_{-0.005}$  &  $0.033^{+0.003}_{-0.003}$ \\
HIP 16563 SE  &  $3807^{+42}_{-44}$  &  $4.42^{+0.09}_{-0.09}$  &  $31.77^{+0.90}_{-0.97}$  &  $1.47^{+0.21}_{-0.19}$  &  $0.56^{+0.02}_{-0.02}$  &  $130.0$  &  $0.345^{+0.007}_{-0.006}$  &  $0.124^{+0.015}_{-0.011}$ \\
HIP 17695  &  $3465^{+51}_{-50}$  &  $4.92^{+0.10}_{-0.10}$  &  $6.60^{+0.66}_{-0.69}$  &  $2.31^{+0.13}_{-0.13}$  &  $0.43^{+0.02}_{-0.03}$  &  $130.0$  &  $0.433^{+0.029}_{-0.020}$  &  $0.337^{+0.069}_{-0.050}$ \\
HIP 18859  &  $6072^{+121}_{-102}$  &  $4.15^{+0.25}_{-0.27}$  &  $20.09$  &  $0.03^{+0.16}_{-0.03}$  &  $1.17^{+0.03}_{-0.03}$  &  $130.0$  &  $0.176^{+0.013}_{-0.016}$  &  $0.003^{+0.001}_{-0.001}$ \\
HIP 81084  &  $3812^{+32}_{-30}$  &  $4.74^{+0.05}_{-0.05}$  &  $3.04^{+0.46}_{-0.49}$  &  $1.57^{+0.06}_{-0.05}$  &  $0.56^{+0.01}_{-0.01}$  &  $130.0$  &  $0.344^{+0.005}_{-0.004}$  &  $0.123^{+0.009}_{-0.009}$ \\
HIP 82688  &  $5658^{+102}_{-101}$  &  $4.49^{+0.15}_{-0.17}$  &  $16.99$  &  $0.13^{+0.28}_{-0.13}$  &  $1.06^{+0.03}_{-0.03}$  &  $130.0$  &  $0.226^{+0.010}_{-0.011}$  &  $0.011^{+0.003}_{-0.002}$ \\
\hline
\multicolumn{9}{c}{\textit{Field based on BANYAN $
\Sigma$}} \\
\hline
TYC 9151-391-1          &  $3616^{+55}_{-56}$  &  $3.55^{+0.09}_{-0.09}$  &  $21.96^{+0.57}_{-0.54}$  &  $2.30^{+0.15}_{-0.15}$  &  $0.53^{+0.06}_{-0.05}$  &  $1.3^{+0.5}_{-0.3}$  &  $1.000^{+0.000}_{-0.000}$  &  $1.000^{+0.000}_{-0.000}$ \\
2MASS J16430128-1754274  &  $3755^{+54}_{-53}$  &  $4.63^{+0.10}_{-0.10}$  &  $8.85^{+0.74}_{-0.70}$  &  $2.07^{+0.12}_{-0.12}$  &  $0.59^{+0.09}_{-\gtrsim0.06}$  &  $76.4^{+\gtrsim91.0}_{-34.0}$  &  $0.383^{+0.053}_{-\gtrsim0.042}$  &  $0.189^{+0.129}_{-\gtrsim0.067}$ \\
HIP 12545               &  $4086^{+31}_{-31}$  &  $4.45^{+0.06}_{-0.06}$  &  $7.65^{+0.47}_{-0.42}$  &  $1.90^{+0.06}_{-0.06}$  &  $0.78^{+0.08}_{-0.07}$  &  $40.9^{+19.4}_{-12.6}$  &  $0.374^{+0.023}_{-0.022}$  &  $0.148^{+0.055}_{-0.046}$ \\
\hline
\end{longtable}

\noindent\textit{Notes.}
Stellar parameters derived from \textit{K}-band iSHELL spectroscopy using the magnetic radiative transfer code MoogStokes.
Class I/flat spectrum source parameters are from \citet{Flores2024} and \citet{Flores2020};  
Class II source parameters are from \citet{Flores2022}; 
Class III source parameters are from this paper. 
Uncertainties are $3\sigma$ deviations from MCMC distributions.
Upper limits on $\langle B \rangle$ correspond to the best-fitting magnetic models, but are reported as upper limits because their visual improvement over the non-magnetic models is only marginal.
Masses, ages, convective-envelope depths, and convective-envelope mass fractions were inferred using the adopted moving-group ages and T$_{K-band}$ with the magnetic Feiden evolutionary models.  
}

\section{Neural-network accelerated interpolation}

Because generating the synthetic spectra is computationally expensive, we developed a neural network as a drop-in replacement for the radiative transfer code. We created a dataset of 4096 synthetic spectra using the effective temperature, surface gravity, projected rotational velocity, and mean surface magnetic field strength as inputs. (Veiling was not a free parameter in the training dataset because it can easily be applied after the spectra have been generated.) These four input stellar parameters were drawn from a Sobol sequence, with the sample spanning a larger region of parameter space than we observe in our targets. 85$\%$ of the spectra were used to train the neural network. The remaining data were used to tune training hyperparameters and to validate performance.

The mean difference between the spectra produced by the neural network and the radiative transfer code is less than 1$\%$ for most input parameters, with the majority showing a difference of less than 0.5$\%$. The spectra generated by the neural network are an excellent visual match. However, we find that the neural network struggles to reproduce the continuum for T$_{eff}<$~3200~K, and that it begins to systematically underestimate the line depth for log(g)~$>$~5.1. We therefore modify our prior to prevent the MCMC walkers from entering these regions of parameter space, and also restrict them to the region encapsulated by our training set to avoid extrapolation. Further details regarding the implementation and performance of the neural network will be described in an upcoming paper.

\section{Class III gravities and inferred internal structure}
\label{app:gravity}

\begin{figure}[ht!]
\centering
\includegraphics[width=0.85\textwidth]{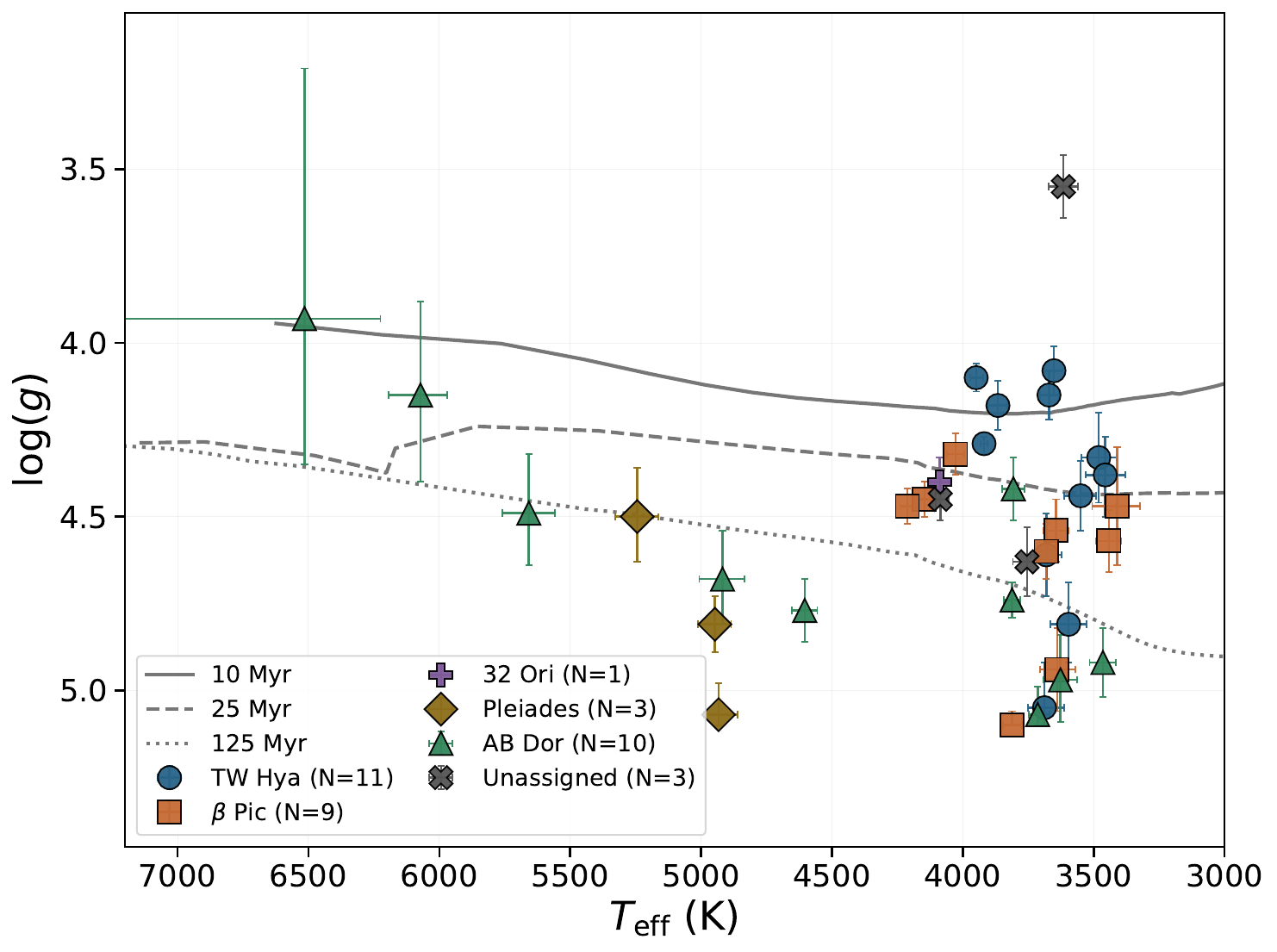}
\caption{Spectroscopic $\log g$ and $T_{\rm eff}$ for the 37 sources from young associations, with symbols identifying their adopted associations and curves showing representative magnetic isochrones. Error bars represent the supplied 3$\sigma$ parameter ranges. Stars without assigned group ages are shown separately.}
\label{fig:classiii-gravity}
\end{figure}

Figure~\ref{fig:classiii-gravity} shows the 37 sources from young associations in the theoretical $\log g$--$T_{\rm eff}$ plane, along with isochrones corresponding to their association ages. We adopt ages of 10, 22.5, 112.5, and 130~Myr for TW~Hydrae, $\beta$~Pic/32~Ori, the Pleiades, and AB~Doradus, respectively. The spectroscopic gravities of sources in the TW~Hydrae, $\beta$~Pic/32~Ori, and AB~Doradus groups are generally scattered around their corresponding isochrones. In contrast, two of the three Pleiades sources exhibit significantly higher gravities than expected. For the 34 stars with assigned association ages, the median difference between the spectroscopic gravities and those predicted by the evolutionary models at the association ages is $+0.14$~dex, with eight stars showing absolute differences greater than 0.3~dex.

\begin{figure}[ht!]
\centering
\includegraphics[width=0.9\textwidth]{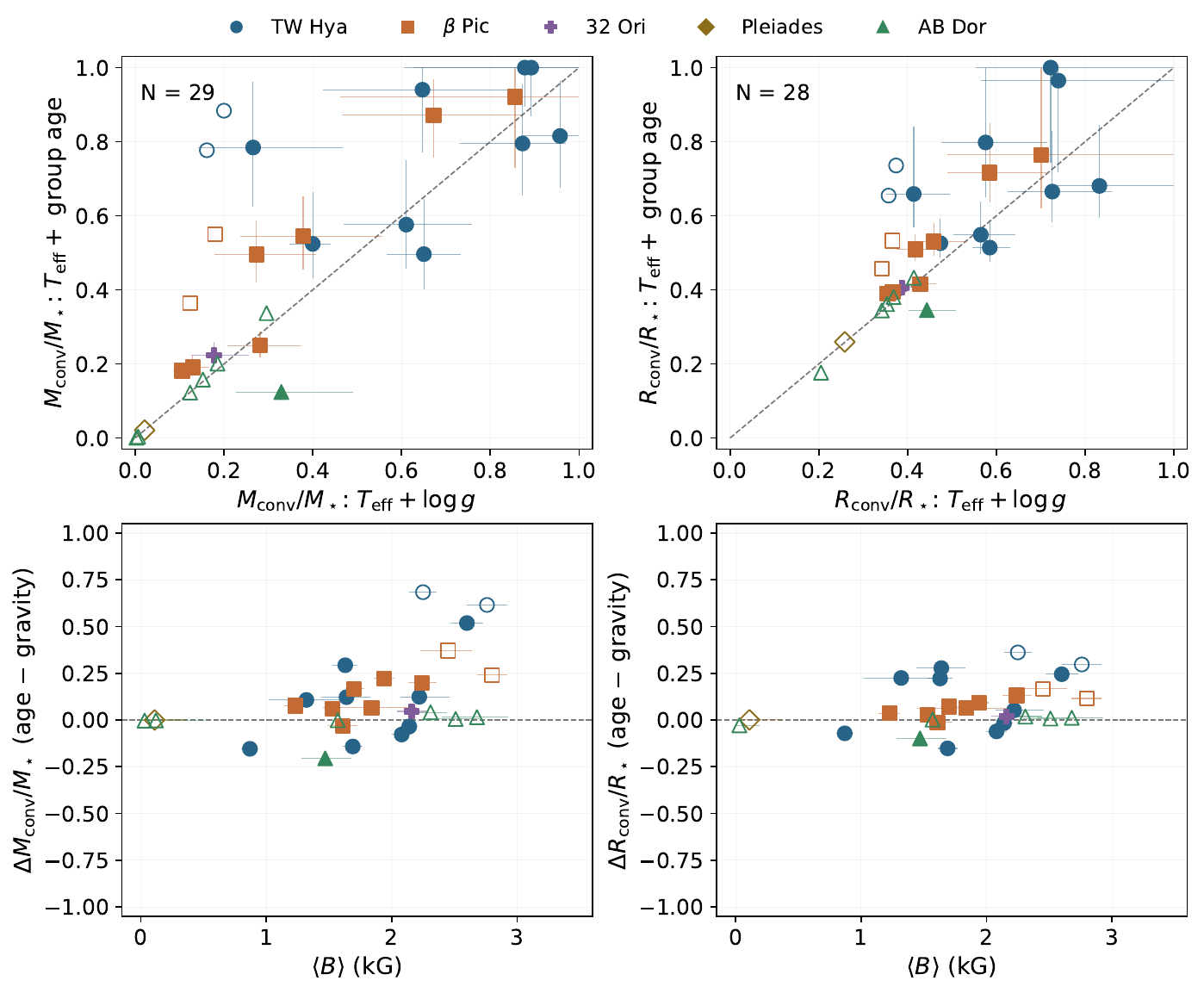}
\caption{Comparison of convective mass fraction (left) and radial depth (right) inferred from temperature and spectroscopic gravity with those inferred using temperature and group age. The lower panels show the difference between the two estimates as a function of magnetic-field strength. Open symbols indicate sources whose gravity uncertainties extend outside the grid, including the cool high-gravity sources assigned to the 200~Myr isochrone.}
\label{fig:gravity-structure}
\end{figure}

To assess how these gravity differences affect the inferred stellar internal structures, we compare the results obtained using $(T_{\rm eff},\log g)$ with those derived from $(T_{\rm eff},\mathrm{group\ age})$ in the upper panels of Figure~\ref{fig:gravity-structure}. For cool stars with spectroscopic gravities exceeding the upper boundary of the model grid, we adopt the internal structures predicted at the grid boundary, corresponding to the 200~Myr isochrone at the measured temperature. We obtain 29 pairs of estimates for the convective mass fraction and 28 for the convective radial depth. The median absolute differences between the two approaches are 0.11 in convective mass fraction and 0.07 in radial depth. Excluding the eight stars assigned to the oldest isochrone leaves these medians unchanged, with 21 and 20 pairs, respectively. The largest individual differences decrease from 0.68 to 0.52 in mass fraction and from 0.36 to 0.28 in radial depth when these stars are excluded.

The lower panels of Figure~\ref{fig:gravity-structure} show the differences in inferred internal structure as a function of magnetic-field strength. Although the choice of method can produce substantial differences for individual stars, our main conclusion remains unchanged: the three stars with convective mass fractions below 10\% have magnetic-field measurements consistent with zero, regardless of whether their internal structures are inferred from spectroscopic gravities or association ages.

\end{appendix}
\end{document}